\documentclass[3p,12pt,authoryear]{elsarticle}

\makeatletter
\def\ps@pprintTitle{%
  \let\@oddhead\@empty
  \let\@evenhead\@empty
  \let\@oddfoot\@empty
  \let\@evenfoot\@oddfoot
}
\makeatother

\usepackage{amsfonts,amssymb,amsmath,amsthm,autobreak,cancel,
            dsfont,mathtools,mathrsfs,siunitx,upgreek}

\usepackage{booktabs,longtable,dcolumn,makecell,
            multicol,multirow,tabularx,xltabular,rotating}

\usepackage{lmodern}                        
\usepackage[activate={true,nocompatibility}]{microtype}
\usepackage[linesnumbered,ruled,vlined]{algorithm2e}         
\usepackage[title,toc,titletoc]{appendix}
\usepackage[pagewise,mathlines]{lineno}     
\usepackage{caption,subcaption}             
\usepackage{enumitem}                       
\usepackage{etoolbox}
\usepackage{float}                          
\usepackage{wrapfig}                        
\usepackage[dvipsnames]{xcolor}             
\usepackage[linktocpage, unicode, linktoc=all, colorlinks=true]{hyperref}  
\usepackage[all]{hypcap}                    
\usepackage{ifthen}                         
\usepackage{lscape}                         
\usepackage{listings,minted}                
\usepackage{csquotes}                       
\usepackage{parskip}                        
\usepackage{seqsplit}                       
\usepackage[rightcaption]{sidecap}          
\usepackage{soul}
\usepackage[absolute]{textpos}              

\graphicspath{{figures/}}

\AtBeginDocument{
    \hypersetup{citecolor=RoyalBlue, filecolor=RoyalBlue, 
                linkcolor=RoyalBlue, urlcolor=RoyalBlue}
}

\theoremstyle{definition}

\counterwithin{remark}{section}
\AtBeginEnvironment{remark}{\vspace{\baselineskip}}

\DeclareMathOperator{\T}{{\top}}

\newcommand{\vect}[1]{\mathbf{#1}}

\newcommand{\barVect}[1]{\overline{\mathbf{#1}}}

\DeclareMathOperator{\tr}{tr}

\DeclareMathOperator{\eq}{eq}
\DeclareMathOperator{\neql}{neq}

\DeclareMathOperator{\sgn}{sign}

\DeclareMathOperator{\vsigma}{\boldsymbol{\upsigma}}
\DeclareMathOperator{\vtau}{\boldsymbol{\uptau}}

\makeatletter
\DeclareRobustCommand\bigop[2][1]{%
  \mathop{\vphantom{\sum}\mathpalette\bigop@{{#1}{#2}}}\slimits@
}
\newcommand{\bigop@}[2]{\bigop@@#1#2}
\newcommand{\bigop@@}[3]{%
  \vcenter{%
    \sbox\z@{$#1\sum$}%
    \hbox{\resizebox{\ifx#1\displaystyle#2\fi\dimexpr\ht\z@+\dp\z@}{!}{$\m@th#3$}}%
  }%
}
\makeatother

\makeatletter
\renewcommand*\env@matrix[1][*\c@MaxMatrixCols c]{%
  \hskip -\arraycolsep
  \let\@ifnextchar\new@ifnextchar
  \array{#1}}
\makeatother

\AtBeginDocument{
    \ifdefined\DIFadd
        \renewcommand{\DIFadd}[1]{{\color{blue}#1}}
    \fi
    \ifdefined\DIFaddFL
        \renewcommand{\DIFaddFL}[1]{{\color{blue}#1}}
    \fi
}

\begin{document}

\begin{frontmatter}

\title{Large compression of elastomers between frictional surfaces: A reduced-order model and inverse characterization}

\author[1]{Bibekananda Datta\corref{cor}}   \ead{bdatta@lanl.gov}
\author[1]{Sushan Nakarmi}
\author[1]{Jeffery A. Leiding}
\author[1]{Nitin P. Daphalapurkar}      
\cortext[cor]{Corresponding author}

\affiliation[1]{
    organization={Theoretical Division, Los Alamos National Laboratory},
    city        ={Los Alamos},
    state       ={NM 87545},
    country     ={USA}
}

\begin{abstract}

Uniaxial compression of elastomers between frictional surfaces is known to alter the stress state, amplify the axial stress response, and introduce additional dissipation. These effects can easily lead to erroneous identification of hyperelastic and viscoelastic parameters if homogeneous deformation is assumed. In this work, we formulate a reduced-order finite deformation boundary value problem for the inhomogeneous deformation of an axisymmetric elastomeric cylinder using a Ritz-type variational method, and we solve it with a global stick-slip-based numerical procedure. We investigate the stress amplification and dissipation characteristics of a Neo-Hookean cylinder under 50\% compressive strain using the proposed model and finite element analyses. By quantifying the error between the two approaches, we determine a practical regime of validity for the reduced-order model, expressed as the maximum compressive strain as a function of cylinder aspect ratio and friction coefficient. Finally, we demonstrate the application of the proposed model to inverse identification of hyperelastic and nonlinear viscoelastic parameters from stress relaxation experiments on nitrile butadiene rubber.

\end{abstract}

\begin{graphicalabstract}

\includegraphics[width=\textwidth]{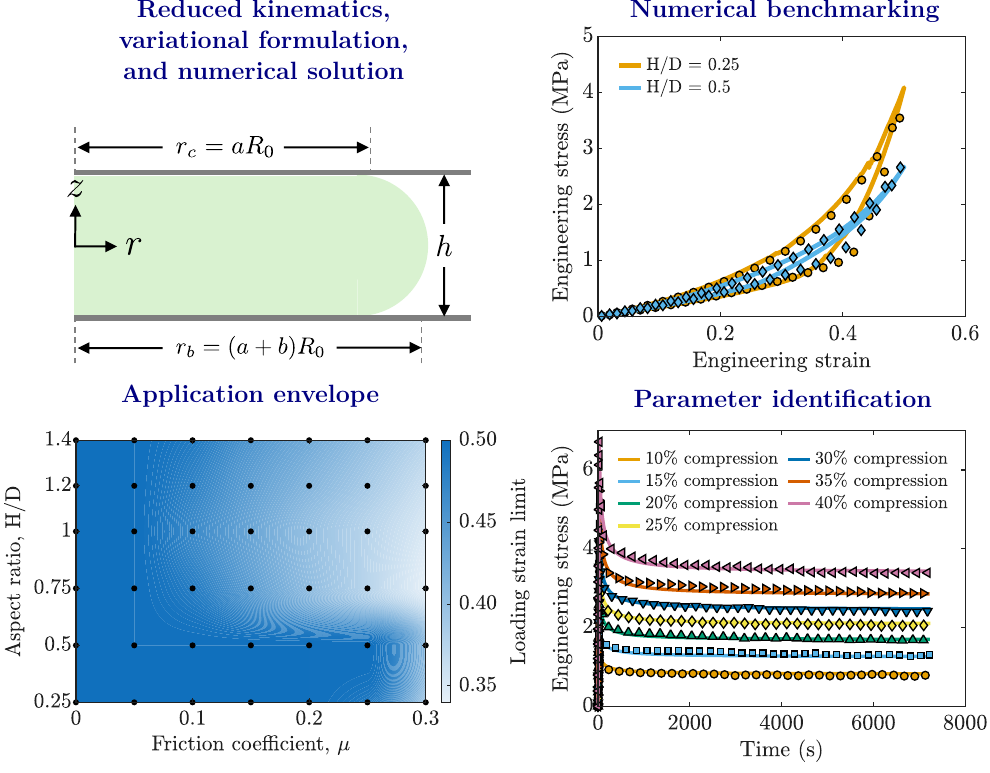}

\end{graphicalabstract}

\begin{highlights}

\item Presented a variational formulation with Ritz-type reduction for large frictional compression of axisymmetric elastomeric cylinders with arbitrary constitutive forms.

\item Performed numerical benchmarking on a Neo-Hookean elastomer and identified a practical regime of validity for the reduced-order model. 

\item Demonstrated inverse identification of hyperelastic and viscoelastic parameters from compressive stress relaxation experiments.

\end{highlights}


\end{frontmatter}


\section{Introduction}
\label{sec:introduction}

Rubber-like elastomers are widely used as load-bearing components, seals, and protective cushions, where they primarily experience compressive loading. Due to their low stiffness, elastomers often undergo a large degree of compression in their service conditions and are therefore commonly characterized in large compression.  Although lubricants are used to minimize friction between the platens and elastomeric specimens during characterization, achieving an ideal uniaxial stress state remains challenging. Under ideal frictionless uniaxial compression, elastomers expand laterally because of their nearly incompressible behavior. Even a small amount of friction can restrict lateral expansion at the end surfaces, producing an inhomogeneous deformation known as barreling. Consequently, the stress state in the elastomer becomes inhomogeneous. 

Prediction of stress in elastomers undergoing large deformation requires adopting finite deformation kinematics and hyperelastic and/or viscoelastic constitutive models. Strain rate-induced increase in stiffness and exhibition of dissipation during loading and unloading are common signatures of viscoelasticity. Friction between the platens and the elastomer can also increase the apparent stiffness and introduce additional dissipation during compression. These overlapping effects make it difficult to identify the sources of stiffness and dissipation. Misattributing them can lead to assuming inappropriate constitutive models and/or incorrect material parameters. Therefore, an appropriate identification technique should be posed as a boundary value problem that accounts for friction at the contact surfaces. For this reason, inverse finite element analyses \citep{kleuterGeneralizedParameterIdentification2007} are still considered to be the most reliable approach and have been used by researchers to identify hyperelastic and viscoelastic parameters of the soft materials from large frictional compression characterization \citep{wuAnalysisEffectsFriction2004,bolCompressivePropertiesPassive2012,bolStaggeredIFEMApproach2013}. Although finite element analyses can provide high-fidelity solutions, the computational cost associated with inverse finite element analysis is high.

Indeed, studies concerning constrained compression of rubber-like elastomers predate modern finite element analyses. Classical pressure-based formulations developed by \citet{gentCompressionBondedRubber1959}, \citet{gentCompressionBendingShear1970}, and \citet{chalhoubEffectBulkCompressibility1990,chalhoubAnalysisInfiniteStripShapedBase1991} employed simplified deformation and stress assumptions to predict compression stiffness, with subsequent extensions addressing compressibility and geometry for perfectly bonded rubbers. More general approaches included three-dimensional linear elastic solutions by \citet{mogheElasticDeformationsConstrained1971}, finite elasticity analyses by \citet{hillLargeElasticCompression1989}, variational formulations by \citet{lingNonlinearLoadDeflectionRelations1992,lingCompressionBondedAnnular1995} and \citet{papouliaCompressionBondedBlocks1996}, and thickness-reduced formulations by \citet{pinarbasiNewFormulationAnalysis2006,pinarbasiCompressionSolidAnnular2008}. For unbonded interfaces, \citet{thorntonAnalysisInterfacialStresses1988} and \citet{gentCompressionRubberBlocks1994a} established the importance of interfacial slipping and frictional restraint. \citet{williamsUsingSimpleCompression2008} developed approximate Coulomb friction solutions for inverse identification of elastic properties and friction coefficients. \citet{kellyEffectFrictionUnbonded2009} extended pressure-based formulations to partially slipping layers, while \citet{gentCompressionRubberDisks2009} examined cylindrical disks during compression and retraction, including reverse slip and frictional energy dissipation. \citet{suhStressResponseRubber2015} investigated asymmetric bonded frictional contact, whereas \citet{konstantinidisCompressionUnbondedRubber2016} incorporated bulk compressibility into frictional compression solutions. Related studies by \citet{weiFiniteTransverselyIsotropic2009} and \citet{polukoshko2016} considered friction-induced end constraints and Ritz variational approximations under small deformation, respectively. More recently, \citet{plautFrictionalSlippageAnnular2024} and \citet{plautFrictionalSlippageElastomeric2024} developed displacement-based solutions satisfying linear elastic equilibrium while approximately enforcing boundary and stick-slip conditions for circular and annular disks. Despite these developments, analytical frictional contact formulations remain predominantly restricted to small-strain elasticity, motivating reduced-order approaches that couple finite deformation, nonlinear constitutive behavior, and evolving frictional contact.

In this article, we develop a reduced-order axisymmetric boundary value problem and a numerical solution procedure for large compression of an elastomeric cylinder with platen friction and arbitrary constitutive laws. In Section \ref{sec:kinematics-and-governing-equations}, we first describe the deformation kinematics of an axisymmetric cylinder and then utilize the principle of virtual work to derive the governing equations for the boundary value problem. Section \ref{sec:constitutive-model} presents the required constitutive relations for the bulk viscoelastic response of elastomers and a rate-independent Coulomb law for the frictional contact with an assumed pressure distribution. Section \ref{sec:numerics} describes the discretization of the governing equations using Gaussian quadrature and the global stick-slip algorithm for frictional contact. The proposed reduced-order model and numerical solution procedure are then validated against finite element analyses for different cylinder aspect ratios and low-to-moderate friction coefficients in Section \ref{sec:numerical-benchmarking}. We compare the stress-strain response and dissipation predicted by the two methods for a Neo-Hookean elastomer during compressive loading and unloading. Furthermore, based on a practically-motivated empirical criterion, we developed a maximum strain validity map for a range of cylinder aspect ratios and friction coefficients. Section \ref{sec:inverse-characterization-example} demonstrates friction-aware viscoelastic parameter identification from compressive stress relaxation of nitrile butadiene rubber, followed by validation against finite element analyses. Finally, Section \ref{sec:conclusions} summarizes the features, limitations, and possible future improvements of the proposed approach.

\section{Reduced kinematics and governing equations}
\label{sec:kinematics-and-governing-equations}

We first introduce a reduced description of the finite deformation of an axisymmetric elastomeric cylinder under frictional compression. The description includes radial stretch, barreling, and axial warping. We then apply the principle of virtual work to derive the reduced governing equations.

\subsection{Reduced kinematics of a compressed axisymmetric cylinder between frictional platens}
\label{sec:axisymmetric-kinematics}

\begin{figure}[!htbp]
    \centering
    \includegraphics[width=0.8\textwidth]{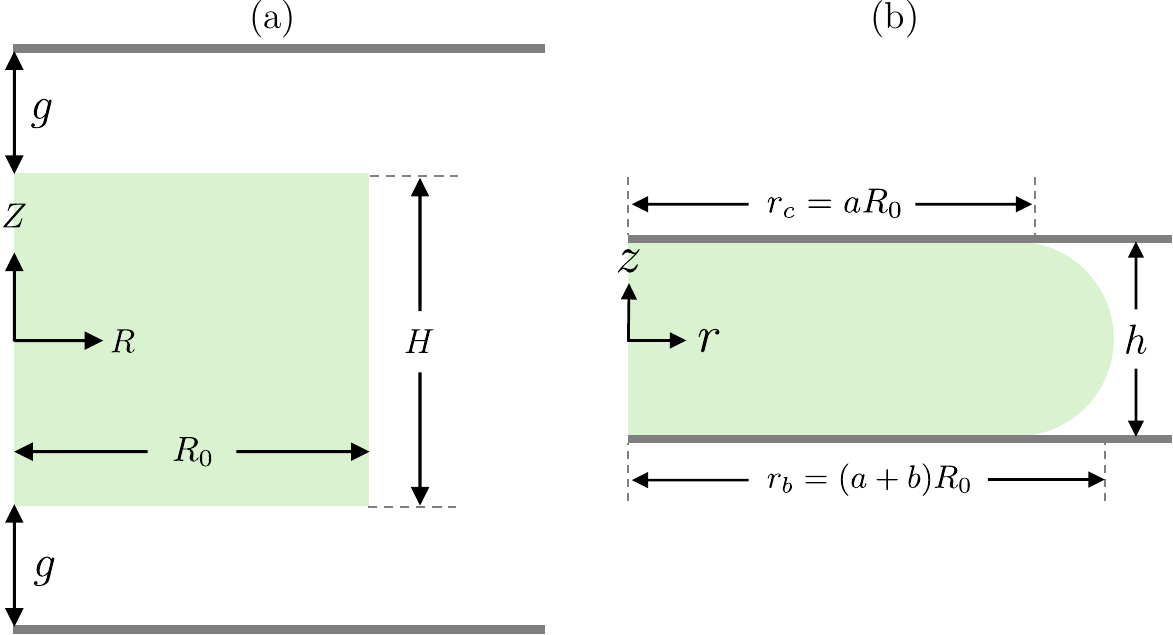}
    \caption{Schematic of an axisymmetric cylindrical solid: (a) undeformed with a height, $H$, and a radius, $R_0$, placed between two platens at a distance $g$, (b) symmetrically compressed with a deformed height, $h$, and a radius, $r$. The  contact radius, $r_c$, and barreling radius, $r_b$, represent the radii along the contact interface $(z=h/2)$ and midplane $(z=0)$, respectively.}
    \label{fig:barrerling_kinematics}
\end{figure}

Under compression between frictional rigid platens, a cylinder departs from the homogeneous deformation associated with ideal frictionless compression and develops a barreled lateral profile and interior axial warping. Frictionless uniaxial compression of a compressible elastomeric cylinder can be described by axial and lateral stretches, whereas barreling requires additional kinematic degrees of freedom. As shown in Figure \ref{fig:barrerling_kinematics}(a), let $R_0$ and $H$ be the radius and height of an undeformed axisymmetric cylinder. A material point is described by $\vect{R} = R \ \vect{E}_R + Z \ \vect{E}_Z \in \mathcal{B}_0$, with $0 \le R\le R_0$ and $-\frac{H}{2} \le Z \le \frac{H}{2}$. Two parallel rigid platens are positioned symmetrically, each a distance, $g$, from the adjacent end surfaces at $Z = \pm H/2$. Friction between the platens and the cylinder produces an inhomogeneous deformation, described by the spatial position, $\vect{r} = r(R,Z) \ \vect{e}_r + z(R,Z) \ \vect{e}_z \in \mathcal{B}$, as shown in Figure \ref{fig:barrerling_kinematics}(b).

As shown in Figure \ref{fig:barrerling_kinematics}(b), to describe barreling of an elastomer under frictional compression, we employ three assumptions: (a) the platens and the contacting surfaces of the cylinder remain horizontal throughout the compression, (b) the axial deformation can accommodate warping within the body, and (c) radial displacement assumes a parabolic shape under compression. Following the parabolic bulging assumption commonly employed in analytical treatments of constrained compression \citep{gentCompressionBondedRubber1959}, and drawing upon the polynomial displacement representations of \citet{lingCompressionBondedAnnular1995} and \citet{konstantinidisCompressionUnbondedRubber2016}, we introduce a parameterized axisymmetric deformation map to accommodate radial barreling, interfacial slip, nonuniform axial compression, and contact separation:
\begin{equation}    \label{eq:r-z_map}
\begin{aligned}
    r(R,Z) & = \left[ a + b(1-\xi^2) \right] R      \\[1mm]
    z(R,Z) & = \lambda Z - g \xi + \frac{w H}{2} \xi (1-\xi^2),
\end{aligned}
\end{equation}
where $a$ is the radial stretch at the contact surfaces, $b$ is the barreling amplitude, $w$ is the axial warping, and $\xi = \frac{2Z}{H}$ is the normalized thickness coordinate. Here, $\lambda$ denotes the platen separation normalized by the undeformed cylinder height, such that the platen positions are $z_{\mathrm p}^{\pm}=\pm\lambda H/2$. Consequently, the deformed specimen height is $h = \lambda H-2g$, which reduces to $h = \lambda H$ under persistent contact, $g = 0$. Our numerical solution assumes persistent contact. However, we retained $g$ in the theoretical formulation for completeness. Therefore, for the given axisymmetric deformation map in Eq. \eqref{eq:r-z_map}, the deformation gradient, $\vect{F} = \nabla_{\vect{R}} \vect{r}$, can be written as:
\begin{equation}    \label{eq:def-grad-cylinder}
\vect{F} =
\begin{bmatrix}
     r_{,R}     &   0       &   r_{,Z}  \\[1mm]
     0          &   r/R     &   0       \\[1mm]
     z_{,R}     &   0       &   z_{,Z}
\end{bmatrix}
=
\begin{bmatrix}
    a + b(1-\xi^2)      &   0               & -\frac{4 b R \xi}{H}      \\[1mm]
    0                   &   a + b(1-\xi^2)  & 0                         \\[1mm]
    0                   &   0               & \lambda - \frac{2g}{H} + w (1 - 3\xi^2)
\end{bmatrix}.
\end{equation}
Although elastomers are often modeled as exactly incompressible materials, our current work admits finite compressibility to allow direct comparison with the finite element analyses. The local volume change is measured by $J  = \det \vect{F} = \frac{r}{R} \left( r_{,R} z_{,Z} - r_{,Z} z_{,R} \right)$. In Section \ref{sec:numerical-benchmarking}, the proposed kinematic description is assessed against FE predictions at different finite bulk-to-shear modulus ratios for a Neo-Hookean elastomer.

\subsection{Principle of virtual work}
\label{sec:virtual-work}

The deformation map in Eq. \eqref{eq:r-z_map} does not enforce pointwise equilibrium. Motivated by earlier variational treatments of constrained rubber compression \citep{lingCompressionBondedAnnular1995,papouliaCompressionBondedBlocks1996,polukoshko2016}, the governing equilibrium equations are derived from the principle of virtual work, incorporating frictional contact within a finite deformation framework \citep{simoAugmentedLagrangianTreatment1992}, which yields one scalar equation for each shape parameter defining the reduced equilibrium boundary value problem.

The internal virtual work, $\delta W_{\rm int}$, is done by the first Piola-Kirchhoff stress, $\vect{P}$, through the virtual deformation gradient, $\delta \vect{F}$, over the undeformed body, $\mathcal{B}_0$. It must balance the contact virtual work, $\delta W_{\rm c}$, done through the kinematically admissible virtual displacement fields, $\delta \vect{x}^{+}$ and $\delta \vect{x}^{-}$, by nominal tractions, $\vect{T}_0^{+}$ and $\vect{T}_0^{-}$, applied on the contact surfaces, $\mathcal{S}_0^{+}$ at $Z = H/2$ and $\mathcal{S}_0^{-}$ at $Z = -H/2$, respectively. The virtual  work statement is therefore:
\begin{equation}    \label{eq:virtual-work}
    \underbrace{\int\limits_{\mathcal{B}_0}   \vect{P}: \delta \vect{F} \ dV_0 }_{\delta W_{\rm int}}
    -
    \underbrace{ \left[ \int\limits_{\mathcal{S}_0^{+}} \vect{T}_0^{+} \cdot \delta \vect{x}^{+} \ dA_0^{+} 
    + \int\limits_{\mathcal{S}_0^{-}} \vect{T}_0^{-} \cdot \delta \vect{x}^{-} \ dA_0^{-} \right] }_{\delta W_{\rm c}} 
    = 0,
\end{equation}
where $dV_0 = 2 \pi R \ dZ \ dR$ is the differential volume, and $dA_0^{+} = dA_0^{-} = 2 \pi R \ dR$ are the areas of upper and lower contact surfaces, respectively, in the reference configuration. 

Since $\vect{F}$ depends on $a$, $b$, $w$, and $g$ through Eq. \eqref{eq:def-grad-cylinder}, its variation, $\delta \vect{F}$, can then be written as:
\begin{equation}    \label{eq:def-grad-variation}
    \delta \vect{F} 
    = \frac{\partial \vect{F}}{\partial a} \delta a
    + \frac{\partial \vect{F}}{\partial b} \delta b
    + \frac{\partial \vect{F}}{\partial w} \delta w
    + \frac{\partial \vect{F}}{\partial g} \delta g.
\end{equation}
By using the definition of $\vect{F}$ from Eq. \eqref{eq:def-grad-cylinder} and its variation from Eq. \eqref{eq:def-grad-variation}, we can express the internal work, $\delta W_{\rm int}$, in the following form:
\begin{equation}    \label{eq:internal-work}
\begin{aligned}
    \delta W_{\rm int}
    = 2 \pi \int\limits_{0}^{R_0} \int\limits_{-H/2}^{H/2} 
    & \Bigg( (P_{r R} + P_{\theta \Theta}) \delta a 
    + \left[ (1 - \xi^2) (P_{r R} + P_{\theta \Theta}) - \frac{4R\xi}{H} P_{rZ} \right] \delta b \\
    &  + (1 - 3\xi^2) P_{z Z} \delta w
    - \frac{2}{H} P_{z Z} \delta g \Bigg) R \ dZ \ dR,
\end{aligned}
\end{equation}
where $P_{rR}$, $P_{zZ}$, $P_{\theta \Theta}$, and $P_{rZ}$ are the components of the first Piola-Kirchhoff stress, $\vect{P}$. Let $\mathcal{T}$ and $\mathcal{P}$ denote the tangential traction and nominal pressure, respectively. The applied nominal tractions, $\vect{T}_0^{+}$ and $\vect{T}_0^{-}$, then can be written as:
\begin{equation}    \label{eq:traction-decomposition}
    \vect{T}_0^{+} = \mathcal{T} \ \vect{e}_r + \mathcal{P} \ (-\vect{e}_z)
    \quad \text{and} \quad
    \vect{T}_0^{-} = \mathcal{T} \ \vect{e}_r + \mathcal{P} \ \vect{e}_z.
\end{equation}
At the contact surfaces, \emph{i.e.}, at $Z = \pm H/2$, the barreling and warping terms vanish because $1-\xi^2 = 0$ at $\xi = \pm 1$, and hence, the deformed position of the contact surfaces depends only on the radial contact stretch, $a$, and gap, $g$. The corresponding kinematically admissible virtual displacements, $\delta \vect{x}^{+}$ and $\delta \vect{x}^{-}$, are therefore given by:
\begin{equation}    \label{eq:displacement-decomposition}
    \delta \vect{x}^{+} = R \delta a \ \vect{e}_r + \delta g \ (-\vect{e}_z)
    \quad \text{and} \quad
    \delta \vect{x}^{-} =  R \delta a \ \vect{e}_r + \delta g \ \vect{e}_z.
\end{equation}
Taking the dot products of the tractions and virtual displacements in Eqs. \eqref{eq:traction-decomposition}--\eqref{eq:displacement-decomposition} and  substituting them into the contact virtual work expression in Eq. \eqref{eq:virtual-work} yields:
\begin{equation} \label{eq:external-work}
    \delta W_{\rm c} = 4 \pi \int\limits_{0}^{R_0} (\mathcal{T} R \delta a + \mathcal{P} \delta g) \ R \ dR.
\end{equation}

By combining the internal and contact virtual work from Eqs. \eqref{eq:internal-work} and \eqref{eq:external-work}, the final form of the virtual work statement can be written as:
\begin{equation}    \label{eq:virtual-work-final}
\begin{aligned}
    \int\limits_{0}^{R_0}  
    \Bigg[ & R \left( N_R + N_{\theta} - 2 R \mathcal{T} \right) \delta a 
    + R \left( B_R + B_{\theta} + R B_Z \right) \delta b  \\
    & 
    +  R W_Z   \delta w
    - R \left( G_Z + 2 \mathcal{P} \right) \delta g \Bigg] \ dR
    = 0,
\end{aligned}
\end{equation}
where
\begingroup
\allowdisplaybreaks
\begin{align*}      \label{eq:force-stress-definition} 
    N_R         & = \int\limits_{-H/2}^{H/2} P_{rR} \ dZ
    && \text{is the resultant radial force}, \nonumber    \\[1mm]
    N_{\theta}  & = \int\limits_{-H/2}^{H/2} P_{\theta\Theta} \ dZ
    && \text{is the resultant circumferential force}, \nonumber    \\[1mm]
    B_R         & = \int\limits_{-H/2}^{H/2} (1-\xi^2) P_{rR} \ dZ
    && \text{is the resultant radial force for barreling},  \nonumber    \\[1mm]
    B_{\theta}  & = \int\limits_{-H/2}^{H/2} (1-\xi^2) P_{\theta\Theta} \ dZ
    && \text{is the resultant circumferential force for barreling}, 
    \stepcounter{equation}\tag{\theequation}  \\[1mm]
    B_Z         & = - \int\limits_{-H/2}^{H/2} \left( \frac{4 \xi}{H} \right) P_{rZ} \ dZ
    && \text{is the resultant shear stress for barreling}, \nonumber    \\[1mm]
    G_Z         & = \frac{2}{H} \int\limits_{-H/2}^{H/2} P_{zZ}\ dZ
    && \text{is the resultant axial stress for gap}, \nonumber    \\[1mm]
    W_Z         & = \int\limits_{-H/2}^{H/2} (1-3\xi^2) P_{zZ} \ dZ
    && \text{is the resultant axial force for warping}. \nonumber
\end{align*}
\endgroup
We should note that $N_R$, $N_{\theta}$, $B_R$, $B_{\theta}$, and $W_Z$ are force measures per unit reference lengths.

\subsection{Governing equations}
\label{sec:governing-equations}

Admissibility of the variations of the kinematic variables, $\delta a$, $\delta b$, $\delta w$, and $\delta g$, in Eq. \eqref{eq:virtual-work-final} requires their coefficients to vanish. Therefore, we can obtain the following governing equations:
\begingroup
\allowdisplaybreaks
\begin{align*}  \label{eq:all-governing-equations}
    \mathcal{R}_a & = \int\limits_{0}^{R_0} R \left( N_R + N_{\theta} - 2 R \mathcal{T} \right) \ dR    = 0, \nonumber \\
    \mathcal{R}_b & = \int\limits_{0}^{R_0}   R \left( B_R + B_{\theta} + R B_Z \right) \ dR    = 0, \stepcounter{equation}\tag{\theequation}  \\
    \mathcal{R}_w & = \int\limits_{0}^{R_0} R W_Z \ dR  = 0, \nonumber \\
    \mathcal{R}_g & = - \int\limits_{0}^{R_0} R \left( G_Z + 2 \mathcal{P} \right) \ dR     = 0.
    \nonumber
\end{align*}
\endgroup
Here, $\mathcal{R}_a$, $\mathcal{R}_b$, $\mathcal{R}_w$, and $\mathcal{R}_g$ are conjugates to the kinematic variables, $a$, $b$, $w$, and $g$, respectively. They must each vanish independently for the body to be in a state of equilibrium. Together, these equations form a coupled nonlinear algebraic system governing radial expansion, barreling, axial warping, and the gap response. Solving this system determines $a$, $b$, $w$, and $g$ consistently with the tangential traction, $\mathcal{T}$, and pressure, $\mathcal{P}$, defined in Eq. \eqref{eq:traction-decomposition}.

The compressive platen force, $F_c$, may be evaluated from the internal stress field as follows:
\begin{equation}    \label{eq:contact-force-int}
    F_{c} = - \frac{1}{H} \int P_{zZ} \ dV_0.
\end{equation}
Additionally, the principle of force equilibrium at the contact surface requires the resultant of the nominal pressure distribution to balance the contact force. The compressive platen force can therefore also be obtained as:
\begin{equation}    \label{eq:contact-force-ext}
    F_{c} = 2\pi \int\limits_0^{R_0} \mathcal{P} R \ dR.
\end{equation}

\section{Constitutive closures}
\label{sec:constitutive-model}

The reduced equilibrium equations given in Eq. \eqref{eq:all-governing-equations} are independent of any constitutive laws. Constitutive relations are needed to connect the stress resultants and contact tractions to inhomogeneous deformation and sliding of the cylinder. This section introduces the constitutive restrictions for the bulk material and the normal and tangential contact laws, subject to the reduced dissipation inequality.

\subsection{Dissipation inequality}
\label{sec:dissipation-inequality}

According to the second law of thermodynamics, entropy production needs to be non-negative. For the present problem, it can be specialized in the following form:
\begin{equation}    \label{eq:global-diss}
    \hat{\mathcal{D}}
    = \int\limits_{\mathcal{B}_0} \left( \vect{P}: \dot{\vect{F}} - \dot{\Psi} \right) \ dV_0
    - \sum_{\alpha = +,-} \int\limits_{\mathcal{S}_0^{\alpha}} \vect{T}_0^{\alpha} \cdot \vect{v}_{\rm r}^{\alpha} \ dA_0^{\alpha} \ 
    \ge 0,
\end{equation}
where $\Psi$ is the strain energy density of the material. The first term in Eq. \eqref{eq:global-diss} is the dissipation associated with the bulk material response, and the second term is the dissipation associated with frictional sliding at the two contact surfaces: $\mathcal{S}_0^{+}$ and $\mathcal{S}_0^{-}$. A sufficient condition for Eq. \eqref{eq:global-diss} to hold for arbitrary deformation and sliding histories is that the bulk and contact contributions are independently non-negative, \emph{i.e.}:
\begin{equation}
    \hat{\mathcal{D}} = \hat{\mathcal{D}}_{\rm ve} + \hat{\mathcal{D}}_{\rm c},
    \qquad
    \hat{\mathcal{D}}_{\rm ve} \ge 0,
    \qquad
    \hat{\mathcal{D}}_{\rm c} \ge 0.
\end{equation}
This decoupling allows the constitutive laws for the bulk material (Section \ref{sec:material-model}) and for the frictional contact (Section \ref{sec:coulomb-law}) to be constructed separately. Eq. \eqref{eq:global-diss} can be further specialized with our assumed deformation gradient (Eq. \eqref{eq:def-grad-cylinder}). However, we retained the generic form to present the constitutive restrictions in a familiar form in the next subsection.

\subsection{Constitutive restrictions for elastomers}
\label{sec:material-model}

As most elastomers exhibit viscoelasticity, we therefore adopted a generalized finite nonlinear viscoelastic framework \citep{reeseTheoryFiniteViscoelasticity1998,bergstromConstitutiveModelingLarge1998} to describe their constitutive behaviors. For an elastomer encompassing multiple non-equilibrium processes pertaining to its viscoelastic behavior, we employ the following multiplicative split of the deformation gradient, $\vect{F}$, for the $k-$th non-equilibrium process \citep{reeseTheoryFiniteViscoelasticity1998}:
\begin{equation}
    \vect{F} = \vect{F}^e_k \vect{F}^v_k
    \qquad \text{where} \  k \in [1, n]
\end{equation}
where $\vect{F}^e_k$ and $\vect{F}^v_k$ are the elastic and viscous deformation gradients, respectively, for the $k-$th non-equilibrium process. We further introduce total and elastic isochoric deformation gradients, $\barVect{F} = J^{-1/3} \vect{F}$ and $\barVect{F}^e_{k} = (J^{e}_{k})^{-1/3} \vect{F}^e_k$, respectively, where $J^e_k = \det(\vect{F}^e_k)$ is the elastic volume change. With the aid of this split, we can now decompose the strain energy densities into deviatoric and volumetric parts. Therefore, the total strain energy density can be written as \citep{reeseTheoryFiniteViscoelasticity1998}:
\begin{equation}   
    \Psi (\barVect{C}, J; \vect{C}^e_k, J^e_k)
    = \underbrace{W_{\eq}(\barVect{C}) + U_{\eq}(J)}_{\Psi_{\eq}(\vect{C})}
    + \sum_{k=1}^n  \left[ \underbrace{ W_{\neql(k)}(\barVect{C}^e_k) 
    +  U_{\neql(k)}(J^e_k) }_{\Psi_{\neql(k)}(\vect{C^e_k})} \right] ,
\end{equation}
where $W_{\eq}$ and $U_{\eq}$ are the deviatoric and volumetric parts of the equilibrium strain energy density, respectively, and $W_{\neql(k)}$ and $U_{\neql(k)}$ are the deviatoric and volumetric parts of the non-equilibrium strain energy density, respectively, for the $k-$th non-equilibrium process. As is standard, $\barVect{C} = \barVect{F}^{\T} \barVect{F}$ and $\barVect{C}^e_k= {\barVect{F}^e_k}^{\T} \barVect{F}^e_k$ are the total and elastic right isochoric Cauchy-Green tensors, respectively. Therefore, the Cauchy stress, $\vsigma$, can be written as a sum of the equilibrium, $\vsigma_{\eq}$, and non-equilibrium parts, $\vsigma_{\neql(k)}$, in the following manner \citep{dattaFiniteViscoelasticConstitutive2026}:
\begin{equation}
\begin{aligned}
    \vsigma
    & =  \underbrace{ J^{-1} \barVect{F} \left( \mathbb{P} : 2 \frac{\partial W_{\eq}} {\partial \barVect{C}} \right) \barVect{F}^{\T} + \frac{\partial U_{\eq}} {\partial J} \mathds{1} }_{\vsigma_{\eq} = \widetilde{\vsigma}_{\eq} + p_{\eq} \mathds{1}}  \\
    & + \sum_{k=1}^n \left[ \underbrace{  J^{-1} \left[ \barVect{F}^e_k \left( \mathbb{P}_{e(k)} : 2 \frac{\partial W_{\neql(k)}} {\partial \barVect{C}^e_k}  \right) {\barVect{F}^e_k}^{\T} \right]
    + \frac{J^e_k}{J} \frac{ \partial U_{\neql(k)} } {\partial J^e_k}  \mathds{1}}_{\vsigma_{\neql(k)} = \widetilde{\vsigma}_{\neql(k)} + p_{\neql(k)} \mathds{1}} \right],
\end{aligned}
\end{equation}

where $\mathbb{P}= \mathbb{I} - \frac{1}{3} \vect{C}^{-1} \otimes \vect{C}$ and $\mathbb{P}_{e(k)} = \mathbb{I} - \frac{1}{3} {\vect{C}^e_k}^{-1} \otimes \vect{C}^e_k$ are known as the total and elastic projection tensors, respectively, and $\mathbb{I}$ is the fourth-order identity tensor. The standard pull-back operation, $\vect{P} = J \vsigma \vect{F}^{-\T}$, can be used to obtain the first Piola-Kirchhoff stress, $\vect{P}$, required in our current formulation.

Finally, by invoking the coaxiality of the non-equilibrium Cauchy stress, $\vsigma_{\neql(k)}$, and the left elastic Cauchy-Green tensor, $\vect{b}^e_k = \vect{F}^e_k {\vect{F}^e_k}^{\T}$, we can write the viscous flow rule as follows \citep{reeseTheoryFiniteViscoelasticity1998,dattaFiniteViscoelasticConstitutive2026}:
\begin{equation}
    -\frac{1}{2} \mathcal{L}_v \vect{b}^e_k {\vect{b}^e_k}^{-1}
    = \vect{F}^e_k \hat{\vect{d}}^v_k {\vect{F}^e_k}^{-1}
    = \vect{d}^v_k
    = \dot{\gamma}^{v}_k \frac{ \widetilde{\vtau}_{\neql(k)}}{\lVert \widetilde{\vtau}_{\neql(k)} \rVert}
\end{equation}
where $\mathcal{L}_v$ is the Lie derivative operator, $\hat{\vect{d}}^v_{k}$ and $\vect{d}^v_k$ are the viscous stretch rate tensors defined in the intermediate and the current configurations, respectively, $\dot{\gamma}^{v}_k$ is the viscous stretch rate, and $\widetilde{\vtau}_{\neql(k)} = J \widetilde{\vsigma}_{\neql(k)}$ and $\lVert \widetilde{\vtau}_{\neql(k)} \rVert$ are the deviatoric non-equilibrium Kirchhoff stress tensor and its Frobenius norm, respectively, for the $k-$th non-equilibrium process. The viscous flow is isochoric; with $J^v_k = 1$ initially, the deviatoric flow rule preserves $J^v_k=1$, and hence $J^e_k = J$. We further assume $\dot{\gamma}_k^v\geq0$ and set $\vect{d}_k^v = \vect{0}$ whenever $\lVert \widetilde{\boldsymbol{\tau}}_{\mathrm{neq}(k)} \rVert = 0$. While the presentation is general, we evaluated the constitutive relations using the assumed deformation gradient, $\vect{F}$, defined in Eq. \eqref{eq:def-grad-cylinder} for the numerical examples presented in Sections \ref{sec:numerical-benchmarking} and \ref{sec:inverse-characterization-example}. For a finite viscoelastic constitutive model, the constitutive update was performed using a predictor-corrector type explicit time integration algorithm described in \citet{dattaFiniteViscoelasticConstitutive2026}.

Setting $\vect{F}^v_k = \mathds{1}$ and $\Psi_{\neql(k)} = 0$ reduces the preceding constitutive description to that of a standard compressible hyperelastic material. In Section \ref{sec:numerical-benchmarking}, we will use a Neo-Hookean model to assess the accuracy of the model, and later in Section \ref{sec:inverse-characterization-example}, we will calibrate a finite viscoelastic material model comprising the Yeoh hyperelastic potential \citep{yeohHyperelasticMaterialModels1997} and the Bergstr\"om-Boyce flow rule \citep{bergstromConstitutiveModelingLarge1998}.

\subsection{Constitutive relations for friction: Coulomb's law}
\label{sec:coulomb-law}

As mentioned earlier, the barreling and warping terms vanish at the contact surfaces, allowing us to write the radial displacement as $u(R) = (a-1)R$, and its rate as $\dot u = \dot a R$. Therefore, the relative sliding velocities of the contact surfaces  with respect to the rigid platens, $\vect{v}_{\rm r}^{+}$ and $\vect{v}_{\rm r}^{-}$, can be written as
\begin{equation}    \label{eq:relative-sliding-velocity}
    \vect{v}_{\rm r}^{+}    = \dot{u} \ \vect{e}_{r} - \dot{g} \ \vect{e}_z
    \quad \text{and} \quad
    \vect{v}_{\rm r}^{-}    = \dot{u} \ \vect{e}_{r} + \dot{g} \ \vect{e}_z .
\end{equation}
Substituting the traction decomposition from Eq. \eqref{eq:traction-decomposition} and the relative sliding velocities from Eq. \eqref{eq:relative-sliding-velocity} into the contact dissipation term in Eq. \eqref{eq:global-diss}, and using $\vect{T}_0^{+} \cdot \vect{e}_z = -\vect{T}_0^{-} \cdot \vect{e}_z$ due to reflection symmetry of the two contact surfaces yields the local dissipation density. We require the resulting contact dissipation density to be non-negative pointwise, which is sufficient to ensure non-negative total contact dissipation:
\begin{equation}    \label{eq:local-diss}
    \mathcal{D}_{\rm c} = - \mathcal{T} \dot{u} - \mathcal{P} \dot{g} \ge 0,
\end{equation}
This local dissipation density  naturally splits into a normal contribution, $-\mathcal{P} \dot g$, and a tangential (frictional) contribution, $-\mathcal{T} \dot u$, which we will now constrain separately.

\subsubsection{Normal contact}
\label{sec:normal-contact}

In the finite element formulation of contact problems, the spatial distribution of contact pressure is computed from the enforcement of the normal contact constraints. In the present reduced-order model, we prescribe its spatial distribution and determine its amplitude from the resultant platen force. Motivated by the parabolic stress distribution in the sticking region of \citet{gentCompressionRubberDisks2009}, we prescribe a single parabolic nominal pressure profile over the platen interface:
\begin{equation}    \label{eq:pressure-distribution} 
    \mathcal{P}(R) = \mathcal{P}_0  \left[ 1- \left( \frac{R}{R_0} \right)^2 \right],
\end{equation}
where $\mathcal{P}_0$ is the pressure amplitude. Substituting the pressure distribution, $\mathcal{P}(R)$, from Eq. \eqref{eq:pressure-distribution} into the contact force, $F_c$, in Eq. \eqref{eq:contact-force-ext} gives the pressure amplitude, $\mathcal{P}_0$:
\begin{equation}    \label{eq:pressure-amplitude}
    \mathcal{P}_0 = \frac{2 F_{c}}{\pi R_0^2}.
\end{equation}
The normal contact pressure, $\mathcal{P}$, and the gap, $g$, cannot be prescribed independently. The surfaces either separate ($g > 0$) and carry no pressure ($\mathcal{P} = 0$), or they remain in contact ($g = 0$) and carry a non-negative pressure ($\mathcal{P} \ge 0$), since contact cannot support tension. These conditions are compactly expressed as the so-called Karush--Kuhn--Tucker (KKT) complementarity conditions:
\begin{equation}    \label{eq:normal-comp}
    g \ge 0, \qquad \mathcal{P} \ge 0, \qquad \mathcal{P} g = 0,
\end{equation}
such that $g = 0, \ \mathcal{P} > 0 $ denotes contact and $ g >0 , \ \mathcal{P} = 0 $ denotes separation. Hence, regardless of separation or contact, $ \mathcal{P} \dot g = 0 $ holds true for all time. This persistency condition eliminates the normal contribution from Eq. \eqref{eq:local-diss}, leaving only the frictional contribution to the dissipation:
\begin{equation}    \label{eq:reduced-diss}
    \mathcal{D}_{\rm c} = - \mathcal{T} \dot{u} \ge 0.
\end{equation}

\subsubsection{Tangential contact}
\label{sec:tangential-contact}

The remaining inequality, Eq. \eqref{eq:reduced-diss}, must be satisfied by a constitutive  law relating the tangential traction, $\mathcal{T}$, to the sliding velocity $\dot u$. In this  work, we adopt the classical Coulomb friction law, which postulates a limiting tangential  traction proportional to the normal pressure as follows:
\begin{equation}    \label{eq:coulomb-law}
    |\mathcal{T}| - \mu \mathcal{P} \le 0,
\end{equation}
where $\mu \ge 0$ is known as the coefficient of friction. Physically, Eq. \eqref{eq:coulomb-law} states that the contact surfaces resist relative sliding, without dissipation, as long as the tangential traction remains below the frictional threshold $\mu\mathcal{P}$. Once sliding occurs, the tangential traction lies at the instantaneous Coulomb limit, $|\mathcal{T}| = \mu \mathcal{P}$, and opposes sliding. The stick and slip regimes are therefore defined as follows:
\begin{equation}
    \text{stick:} \quad \dot{u} = 0,    \quad   |\mathcal{T}| \le \mu \mathcal{P},
    \qquad \text{and} \qquad
    \text{slip:} \quad \dot{u} \neq 0,  \quad   |\mathcal{T}| = \mu \mathcal{P}.
\end{equation}
In the stick regime, the surfaces have no relative sliding and, consequently, no frictional dissipation, consistent with Eq. \eqref{eq:reduced-diss}. In the slip regime, the tangential constraint is relaxed, and the tangential traction is determined by the direction of sliding:
\begin{equation}    \label{eq:slip-eq}
    \mathcal{T} = - \mu \mathcal{P}  \  \sgn(\dot{u}),
\end{equation}
which opposes the sliding velocity $\dot u$, as required by Eq. \eqref{eq:reduced-diss}.

Finally, substituting Eq. \eqref{eq:slip-eq} into Eq. \eqref{eq:reduced-diss} and integrating the local dissipation density over both contact surfaces ($\alpha = +,-$) and the circumference gives the total frictional dissipation rate:
\begin{equation}    \label{eq:fric-diss}
    \hat{\mathcal{D}}_{\rm c}
    = 4 \pi \mu \int\limits_{0}^{R_0} \mathcal{P} | \dot{u} | \ R \ dR \ge 0,
\end{equation}
which is non-negative since $\mu \ge 0$, $\mathcal{P} \ge 0$ by  Eq. \eqref{eq:normal-comp}, and $|\dot u| \ge 0$, thereby satisfying the contact dissipation inequality. By substituting $ |\dot{u}| = R |\dot{a}|$ into Eq. \eqref{eq:fric-diss}, we can obtain the expression for frictional resistance, $Q_{c}$, as follows:
\begin{equation}    \label{eq:friction-resistance-integral}
    Q_{c} = 4 \pi \mu \int\limits_0^{R_0} \mathcal{P} R^2 \ dR,
\end{equation}
which is a thermodynamic conjugate to the radial contact stretch rate, $|\dot{a}|$, such that $\hat{\mathcal{D}}_{\rm c} = Q_{c} |\dot{a}|$. Substitution of the assumed pressure distribution, $\mathcal{P}(R)$, from Eq. \eqref{eq:pressure-distribution} and the corresponding pressure amplitude expression, $\mathcal{P}_0$, from Eq. \eqref{eq:pressure-amplitude} into Eq. \eqref{eq:friction-resistance-integral} yields:
\begin{equation}
     Q_{c} = \frac{16}{15} \mu F_{c} R_0.
\end{equation}

\section{Numerical solution procedure and implementation}
\label{sec:numerics}

Finite deformation kinematics and general nonlinear constitutive forms adopted for elastomers make obtaining an analytical solution for the proposed boundary value problem challenging. Hence, we adopted Gaussian quadrature and a global stick-slip based method to obtain numerical solutions, which are described in detail in this section.

\subsection{Discretization of the governing equations}
\label{sec:governing-equations-discretization}

Tracking the platen displacement separately from the material deformation appeared to be numerically challenging. Hence, we specialized the numerical solution of the boundary value problem to the case of persistent platen contact, \emph{i.e.}, $g = 0$. By eliminating $\mathcal{R}_g$ from Eq. \eqref{eq:all-governing-equations}, the current numerical implementation solves for three reduced variables: $\vect{q} = [ a, \ b, \ w ]^{\T} $. Unlike homogeneous deformation, for which the constitutive relations can be evaluated at a single material point, the constitutive response is evaluated at each quadrature point and integrated over the domain to assemble the three reduced equilibrium equations. By recognizing the integral forms of the corresponding governing equations in Eq. \eqref{eq:all-governing-equations}$_{1-3}$, we employed a Gaussian quadrature rule to evaluate them. Besides radial integration, the through-thickness integration is required to resolve the $\xi$-dependent radial deformation, shear deformation, and axial warping in the prescribed kinematic description given by Eq. \eqref{eq:r-z_map}. The assumed deformation map gives a Jacobian, $J$, that is a sixth-order polynomial in the normalized thickness coordinate, $\xi$. Consequently, the quadratic volumetric energy can contain terms up to twelfth order in $\xi$. We therefore selected seven-point Gauss quadrature through the thickness, $n_Z = 7$, to integrate these contributions exactly and retained the same quadrature order radially, $n_R = 7$, for consistency, resulting in a $7 \times 7$ quadrature grid in the $R-\xi$ plane. Using the standard Gaussian quadrature rule, the three equilibrium equations, $\mathcal{R}_a$, $\mathcal{R}_b$, and $\mathcal{R}_w$, were discretized as follows:
\begingroup
\allowdisplaybreaks
\begin{align*}      \label{eq:discretized-reduced-governing-equations}
    Q_a & = \sum_{i=1}^{n_R} \sum_{j=1}^{n_Z}
    W_{ij} \left( P_{rR} + P_{\theta\Theta} \right)_{ij}, \\
    Q_b & = \sum_{i=1}^{n_R} \sum_{j=1}^{n_Z}
    W_{ij}
    \left[ (1 - \xi_j^2) \left( P_{rR} + P_{\theta\Theta} \right)_{ij}
            - \frac{4 R_i \xi_j}{H} (P_{rZ})_{ij} \right], 
    \stepcounter{equation}\tag{\theequation} \\
    Q_w & = \sum_{i=1}^{n_R} \sum_{j=1}^{n_Z}
    W_{ij} (1 - 3 \xi_j^2) (P_{zZ})_{ij}.
\end{align*}
\endgroup
Here, $R_i$ are the radial Gauss points mapped to $[0,R_0]$, and $\xi_j$ are the through-thickness Gauss points on $[-1,1]$, with $Z_j = \left( \frac{H}{2} \right) \xi_j$. Using the standard Gauss-Legendre weights, $\omega_i$ and $\omega_j$, the axisymmetric quadrature weights are $ W_{ij} = 2\pi R_i \left( \frac{R_0}{2}\omega_i \right) \left( \frac{H}{2}\omega_j \right)$. The generalized forces in Eq. \eqref{eq:discretized-reduced-governing-equations} retain the circumferential integration factor $2\pi$, which was divided out in Eq. \eqref{eq:all-governing-equations}. At this stage, $Q_a$ in Eq.~\eqref{eq:discretized-reduced-governing-equations} contains only the internal contribution associated with radial contact stretch, $a$. The tangential contact contribution is introduced through a global stick-slip procedure described in the following subsection.

\subsection{Solution procedure based on global stick-slip states} 
\label{sec:global-stick-slip-method}

In this work, the contact interface displacement, $u(R)=(a-1)R$, is represented by a single kinematic variable. Therefore, we use a simple interface-wide global stick-slip state and do not resolve simultaneous sticking and slipping subregions as commonly seen in finite element methods. At $t=t_{n+1}$, for a prescribed stretch, $\lambda_{n+1}$, we begin with a stick trial based on the previously converged solution, $\vect{q}_n = [a_n, b_n, w_n]^{\T}$, by enforcing $a_{n+1} = a_n$. The remaining unknown variables, $b_{n+1}$ and $w_{n+1}$, are initialized using the previously converged solution, \emph{i.e.}, $b_{n+1}^{(0)} = b_n$ and $w_{n+1}^{(0)} = w_n$. For the $k-$th iteration, the deformation gradient, $\vect{F}_{n+1}^{(k)}$, is formed at each quadrature point from Eq. \eqref{eq:def-grad-cylinder}. The corresponding first Piola-Kirchhoff stress, $\vect{P}_{n+1}^{(k)}$, is then obtained from the constitutive relations given in Section \ref{sec:material-model} for a specific material model, and a stick residual is assembled as:
\begin{equation}
    \vect{r}_{\mathrm{stick}, n+1}^{(k)}
    =
    \begin{bmatrix}
        Q_b^{(k)} \\
        Q_w^{(k)}
    \end{bmatrix}_{n+1}.
\end{equation}
Here, $b^{(k)}_{n+1}$ and $w^{(k)}_{n+1}$ are iteratively updated until the stick residual, $\vect{r}_{\mathrm{stick}, n+1}^{(k)}$, satisfies the prescribed convergence tolerance. Following convergence of the stick trial, the axial reaction and the generalized tangential reaction required to maintain sticking are evaluated. We denote by $Q_{a,n+1}^{\mathrm{stick}}$ the generalized radial reaction evaluated at the converged stick-trial solution, with $a_{n+1}=a_n$, and by $Q_{c,n+1}^{\mathrm{stick}}$ the corresponding frictional resistance. Consistent with Eq. \eqref{eq:contact-force-int}, the compressive platen force, $F_{c, n+1}$, is obtained numerically from the same quadrature rule as:
\begin{equation}    \label{eq:discretized-platen-force}
    F_{c, n+1} = \max \left( - \frac{1}{H} \sum_{i=1}^{n_R} \sum_{j=1}^{n_Z} W_{ij} (P_{zZ})_{ij}, \ 0 \right)_{n+1}.
\end{equation}
The resulting contact force, $F_{c, n+1}$, determines the frictional resistance, $Q_{c, n+1}$, through the contact relation developed in Section~\ref{sec:coulomb-law}. The converged stick solution is considered admissible if $|Q_{a, n+1}^{\mathrm{stick}}| \leq Q_{c, n+1}^{\mathrm{stick}}$, and the stick solution is accepted.

When a stick solution is not available, the entire contact interface is allowed to slip and the radial stretch, $a_{n+1}$, is then considered as an additional unknown. For the $k$-th nonlinear iteration, the trial reduced variables are $\vect{q}_{n+1}^{(k)}=[a_{n+1}^{(k)}, \ b_{n+1}^{(k)}, \ w_{n+1}^{(k)}]^{\T}$, and the corresponding slip residual is given as:
\begin{equation}
    \vect{r}_{\mathrm{slip}, n+1}^{(k)}
    =
    \begin{bmatrix}
        Q_a^{(k)} - s Q_{c}^{(k)} \\
        Q_b^{(k)} \\
        Q_w^{(k)}
    \end{bmatrix}_{n+1}.
\end{equation}
Here, $s_{n+1} = - \sgn(\dot{a}_{n+1})$ denotes the sign of the generalized tangential contact reaction, which opposes radial sliding, and its trial value was set to $s_{n+1} = \sgn(Q_{a, n+1}^{\mathrm{stick}})$. If the stick reaction is numerically negligible, the slip direction from the previous increment is retained provided no load reversal has occurred. Following a load reversal, or when no previous slip direction is available, the slip direction is reinitialized from $\sgn (a_n-1)$. The compressive platen force, $F_{c, n+1}^{(k)}$, and the frictional resistance, $Q_{c, n+1}^{(k)}$, are re-evaluated from the current trial stress field at every nonlinear iteration. The converged stick solution is used to initialize the slip calculation, with a small perturbation applied to the radial contact stretch, $a$, in the anticipated slip direction. The deformation gradient, $\vect{F}_{n+1}^{(k)}$, constitutive response, $\vect{P}_{n+1}^{(k)}$, and slip residual, $\vect{r}_{\mathrm{slip}, n+1}^{(k)}$, are then iteratively reevaluated until the slip residual satisfies the prescribed convergence tolerance.

Once either the stick or slip solution is accepted, the converged solution, $\vect{q}_{n+1}$, and the corresponding constitutive state variables at all quadrature points are considered as the solution at $t_{n+1}$. The converged solution at $t_{n+1}$ is subsequently used to compute the compressive platen force, $F_c$, and engineering stress, $\sigma_{\rm eng} = F_c/A_0$, where $A_0 = \pi R_0^2$ is the undeformed cross-sectional area of the cylinder. We implemented this boundary value problem in MATLAB and used the bounded nonlinear least-squares solver, \texttt{lsqnonlin}, to solve the stick and slip subproblems.

\section{Numerical benchmarking}
\label{sec:numerical-benchmarking}

This section compares the proposed reduced-order model with finite element simulations of large frictional compression of a Neo-Hookean elastomer. We vary the friction coefficient, cylinder aspect ratio, and bulk compressibility to assess the validity and the applicability of the proposed model. Throughout this work, compressive stresses and strains are reported as positive, with the axial Cauchy stress contours representing $-\sigma_{zz}$.

\subsection{Finite element analyses of compression of a Neo-Hookean elastomer}
\label{sec:finite-element-analyses}

\begin{figure}[!ht]
    \centering
    \includegraphics[width=0.6\textwidth]{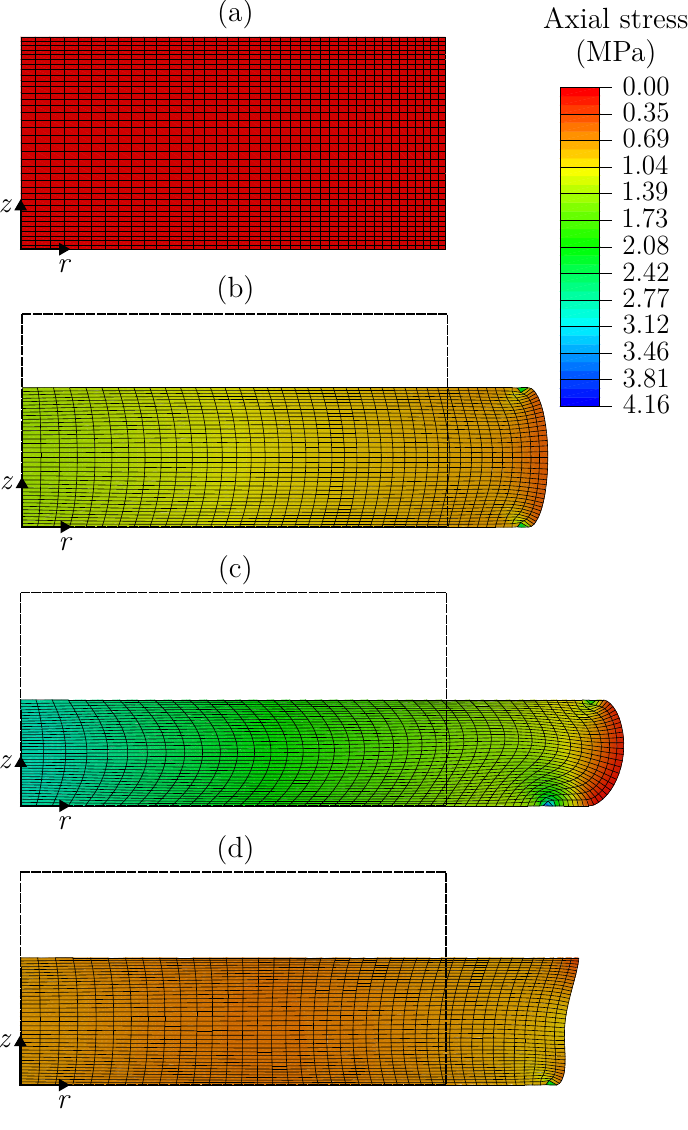}
    \caption{Contours of the Cauchy stress, $\sigma_{zz}$, at selected stages of compressive loading and unloading for a cylinder with an aspect ratio, $H/D = 0.25$, and friction coefficient, $\mu = 0.1$: (a) undeformed, (b) onset of lateral surface rollover at 34.2\% strain during loading, (c) fully deformed at the end of the loading (50\% compression strain), and (d) after separation of the lateral surface from the top platen while remaining partially in contact with the bottom platen at 40\% strain during unloading. The dashed lines in (b)–(d) indicate the undeformed cylinder profile; the platens are omitted for clarity.}
    \label{fig:stress_contour_short_cylinder}
\end{figure}

\begin{figure}[!htbp]
    \centering
    \includegraphics[width=\textwidth]{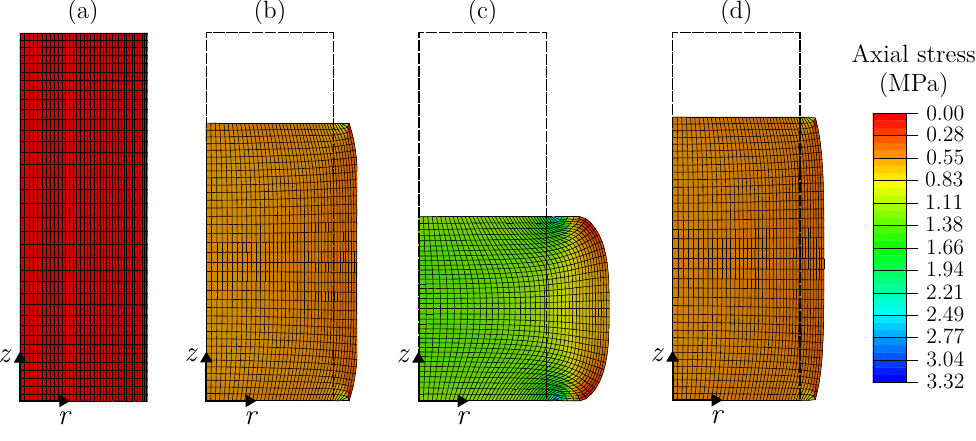}
    \caption{Contours of the Cauchy stress, $\sigma_{zz}$, at selected stages of compressive loading and unloading for a cylinder with an aspect ratio, $H/D = 1.4$, and friction coefficient, $\mu = 0.25$: (a) undeformed, (b) onset of lateral surface rollover at 24.6\% strain during loading, (c) fully deformed at the end of the compression (50\% strain), and (d) after separation of the lateral surface from both platens at 23\% strain during unloading. The dashed lines in (b)–(d) indicate the undeformed cylinder profile; the platens are omitted for clarity.}
    \label{fig:stress_contour_tall_cylinder}
\end{figure}

In this work, we chose finite element analyses of large frictional compression of an elastomer as the benchmark to verify and validate our model. We performed the simulations in Abaqus/Explicit \citep{dassaultsystemesSIMULIAUserAssistance2020} to avoid the convergence issues in Abaqus/Standard associated with severe element distortion and frictional contact. All cylinders had a diameter of $D = 20$ mm, and their heights were varied to obtain aspect ratios $H/D = 0.25, 0.5, 0.75, 1, 1.2, \ \text{and}\ 1.4$. The cylinders were placed between two analytical rigid platens with a prescribed friction coefficient between the contacting surfaces of the cylinder and the platens. These cylinders were discretized using non-uniform 4-node reduced integration axisymmetric quadrilateral (CAX4R) elements with the smallest elements biased towards the contact surfaces. Table \ref{tab:parametric_mesh} lists the geometric parameters, dimensions of the smallest and largest elements, and the total number of elements for each cylinder used in the analyses. The undeformed meshes for the cylinders with aspect ratios $H/D = 0.25$ and $1.4$ are shown in Figures \ref{fig:stress_contour_short_cylinder}(a) and \ref{fig:stress_contour_tall_cylinder}(a), respectively. The contacts between the cylinder and rigid platens were modeled using a finite sliding, node-to-surface based formulation with a kinematic constraint, hard normal contact, and a Coulomb friction law in the tangential direction. For the Coulomb friction law, we chose low-to-moderate friction coefficients, $\mu = 0, 0.05, 0.1, 0.15, 0.2, 0.25, \ \text{and}\ 0.3$.

\begin{table}[!htbp]
    \centering
    \small
    \renewcommand{\arraystretch}{1.15}
    \begin{tabular}{ccccc}
        \toprule \toprule
        \shortstack{Aspect ratio \\$H/D$}               &
        \shortstack{Height\\(mm)}                       &
        \shortstack{Smallest element\\(mm $\times$ mm)} &
        \shortstack{Largest element\\(mm $\times$ mm)}  &
        \shortstack{Total \\elements}                   \\
        \toprule \toprule
        0.25 &  5 & $0.174825 \times 0.099206$ & $0.342922 \times 0.186564$ & 1440 \\
        0.50 & 10 & $0.174825 \times 0.198413$ & $0.342922 \times 0.373127$ & 1440 \\
        0.75 & 15 & $0.174825 \times 0.297619$ & $0.342922 \times 0.559691$ & 1440 \\
        1.00 & 20 & $0.174825 \times 0.396825$ & $0.342922 \times 0.746254$ & 1440 \\
        1.20 & 24 & $0.174825 \times 0.476190$ & $0.342922 \times 0.895505$ & 1440 \\
        1.40 & 28 & $0.174825 \times 0.555556$ & $0.342922 \times 1.044756$ & 1440 \\
        \bottomrule
    \end{tabular}
    \caption{Finite element meshes used in the Abaqus/Explicit parametric studies. All cylinders have a diameter of 20 mm and were discretized using 40 elements in the radial direction and 36 in the axial direction.}
    \label{tab:parametric_mesh}
\end{table}

Although the boundary value problem formulation is independent of the material law, using a constitutive model with many parameters would make it harder to isolate contact-related effects. We therefore use a compressible Neo-Hookean model for benchmarking. Specifically, we chose the following form of a compressible Neo-Hookean potential:
\begin{equation}
    \Psi(\bar{I}_1, J) = C_{10} (\bar{I}_1 - 3) + \frac{1}{D_1} (J-1)^2,
\end{equation}
where $C_{10} = G/2$ and $D_1 = 2/K$ are the material parameters with $G$ and $K$ representing the shear and bulk moduli of a Neo-Hookean elastomer, respectively. We chose a silicone-based elastomer, Sylgard 184, to perform all of the analyses in this section since it exhibits negligible viscoelastic hysteresis in tension and compression \citep{sandiaPolymerProperties}. Based on the polymer properties database by \citet{sandiaPolymerProperties}, Sylgard 184 has a shear modulus, $G = 0.613$ MPa, and a bulk-to-shear modulus ratio, $K/G \approx 1500$, near room temperature, indicating near-incompressible behavior. However, in our finite element simulations, we used a bulk-to-shear modulus ratio, $K/G = 100$, in the baseline simulations to limit the computational cost, because a larger $K/G$ ratio reduces the stable time increment in Abaqus/Explicit.

We performed 42 simulations by varying the cylinder aspect ratio, $H/D$, and friction coefficient, $\mu$. For all cases, we fixed the centerline, $R=0$, of the cylinders by prescribing zero radial displacement, $u_r(R=0,Z) = 0$, throughout the simulations. We constrained the axial displacement of the bottom-center node of the cylinder to suppress rigid body motion of the cylinder. The top platen was lowered at a constant velocity, $v_z$, corresponding to a nominal compressive strain rate of $\dot{\varepsilon}_{\rm eng} = 0.1$/s until 50\% nominal strain (loading). The platen was then retracted at the same velocity (unloading). The bottom platen remained fixed throughout loading and unloading. No additional mass scaling was applied in these simulations (mass scaling factor of 1). For each case, the engineering stress was computed by normalizing the axial reaction force of the platen by the undeformed (nominal) cross-sectional area of the cylinder. In the next subsection, we will directly compare the finite element (FE) and reduced-order model (ROM) predictions of the engineering stress and dissipation.

\begin{figure}[!htb]
    \centering
    \includegraphics[width=0.5\textwidth]{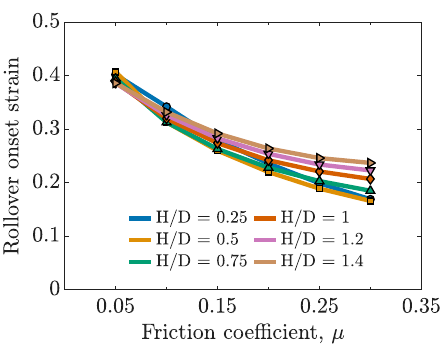}
    \caption{Compressive strain at the onset of lateral surface rollover as a function of friction coefficient, $\mu$, and cylinder aspect ratio, $H/D$, for a Neo-Hookean elastomer with $G = 0.613$ MPa and $K = 100G$.}
    \label{fig:rollover_onset}
\end{figure}

Figure \ref{fig:stress_contour_short_cylinder} shows the snapshots of the Cauchy stress, $\sigma_{zz}$, contour during the loading and unloading of the cylinder with an aspect ratio, $H/D = 0.25$, and friction coefficient, $\mu = 0.1$. From Figure \ref{fig:stress_contour_short_cylinder}(b), we can observe the barreling of the cylinder due to frictional constraint and inhomogeneous axial stress distribution along the radial direction. At 34.2\% compressive strain, the original contact topology changed as the lateral surface of the cylinder came in contact with the top and the bottom platens. As illustrated in Figure \ref{fig:stress_contour_short_cylinder}(c), at the maximum compression of 50\% strain, the lateral profile became asymmetric, with a larger portion of the lateral surface contacting the bottom platen than the top platen. The deformed shape and stress contours remained unchanged when we repeated the simulation with half the prescribed velocity applied to each platen; those results are therefore not shown. By 40\% strain during unloading, the lateral surface had separated from the top platen but remained partly in contact with the bottom platen (see Figure \ref{fig:stress_contour_short_cylinder}(d)). Figure \ref{fig:stress_contour_tall_cylinder} shows the snapshots of the Cauchy stress, $\sigma_{zz}$, contour of another representative case from our parametric study with a cylinder aspect ratio, $H/D = 1.4$, and friction coefficient, $\mu = 0.25$. From Figure \ref{fig:stress_contour_tall_cylinder}(b), we observe the lateral surface came in contact with the top and bottom platens around 24.6\% strain and the axial stress contour was fairly homogeneous compared to the previous case. The lateral surface remained in contact until the maximum compressive strain of 50\%. However, unlike the previous case, the deformed shape was reasonably symmetric (see Figure \ref{fig:stress_contour_tall_cylinder}(c)). During unloading, the release of the lateral surface from both platens was also fairly symmetric in this case as shown in Figure \ref{fig:stress_contour_tall_cylinder}(d). In both cases illustrated here, we observed inhomogeneous stress distribution and localization in the barreled region at  maximum compression; however, the stress gradient in the barreled region was higher for the latter case.

Since our proposed reduced-order model does not resolve any change in contact topology, we investigated this phenomenon from finite element simulations in an attempt to understand how it may limit the application of our model. The onset of lateral surface rollover was identified when the gap between the platen and the lateral surface nodes was less than $10^{-5} H$ and contact pressure was greater than $10^{-4}G$. Figure \ref{fig:rollover_onset} illustrates the strain at the onset of change in contact topology during loading. It is immediately evident that the higher the friction coefficient, the lower the strain at the onset of lateral surface rollover. At the lowest friction coefficient, $\mu=0.05$, the range of dispersion for different aspect ratios is about 2.1\% strain, and at the highest friction coefficient, $\mu = 0.3$, the range of dispersion is about 7.1\% strain. However, the effect of cylinder aspect ratio is not monotonic over the range of friction coefficients studied in this work.

\subsection{Numerical comparison of reduced-order model with finite element analyses}

We repeated the 42 finite element cases using the reduced-order model, retaining the same material properties, geometries, and friction coefficients. Briefly, we applied 50\% compressive strain (loading-unloading) to a Neo-Hookean elastomer (Sylgard 184) with a shear modulus, $G=0.613$ MPa, and bulk-to-shear modulus ratio, $K/G = 100$. We retained the same cylinder aspect ratios, $H/D = 0.25, 0.5, 0.75, 1, 1.2, \ \text{and} \ 1.4$, and friction coefficients, $\mu = 0, 0.05, 0.1, 0.15, 0.2, 0.25, \ \text{and} \ 0.3$, as the finite element analyses. Across the 42 Sylgard 184 loading–unloading cases, the runtime per forward simulation ranged from 10.38 to 13.86 s for the ROM, with a mean of 12.67 s and a median of 12.82 s. The corresponding Abaqus/Explicit simulations took 1.36–10.73 h, with a mean of 3.12 hrs and a median of 2.40 hrs. In the absence of platen friction, the FE and ROM stress–strain predictions coincide, with no friction-induced stress amplification or hysteresis as illustrated in Figure \ref{fig:frictionless_comparison}.

\begin{figure}[!ht]
    \centering
    \includegraphics[width=0.5\textwidth]{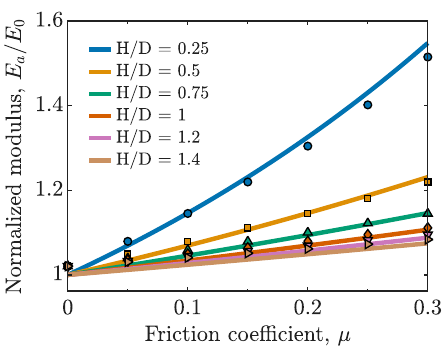}
    \caption{Normalized apparent compressive modulus as a function of friction coefficient, $\mu$, and cylinder aspect ratio, $H/D$, for a Neo-Hookean elastomer with $G = 0.613$ MPa and $K = 100G$. The solid lines represent the analytical solution from \citet{williamsUsingSimpleCompression2008} and the symbols represent the ROM predictions.}
    \label{fig:apparent_modulus}
\end{figure}

\begin{figure}[!ht]
    \centering
    \includegraphics[width=\textwidth]{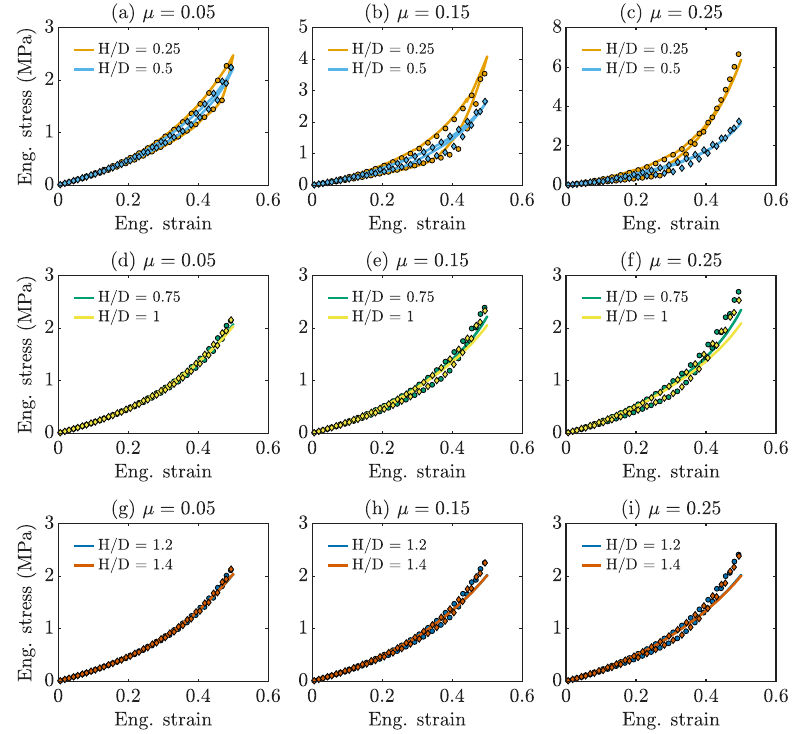}
    \caption{Comparison of the engineering stress–strain responses predicted by Abaqus/Explicit finite element analyses (solid lines) and the reduced-order model (symbols) for cylinders with aspect ratios, $H/D = 0.25, 0.5, 0.75, 1.0, 1.2, \ \text{and}\  1.4$, and friction coefficients, $\mu = 0.05, 0.15, \ \text{and}\ 0.25$, for a Neo-Hookean elastomer with $G = 0.613$ MPa and $K = 100G$.}
    \label{fig:stress_strain_compare}
\end{figure}

Since the overall compressive stress-strain response is nonlinear for a hyperelastic material, the stress amplification due to frictional constraint is strain-dependent. However, in the limit of small deformation, the apparent compressive modulus, $E_a$, should be comparable to the following analytical solution proposed by \citet{williamsUsingSimpleCompression2008} for compressible linear elastic materials:
\begin{equation}    \label{eq:analytical_sol_williams}
    \frac{E_a}{E_0} = \frac{1}{2 (2 \nu \mu S)^2} \left[ \exp(4 \nu \mu S) - (1 + 4 \nu \mu S) \right],
\end{equation}
where $E_0$ is the intrinsic Young's modulus of the material, $\nu$ is the Poisson's ratio, and $S = D/(2H)$ is the aspect ratio of the cylinder defined in their work\footnote{In this work, we set $H/D$ as the aspect ratio for the cylinders. It is also common in the literature to define the compression shape factor, $S_{\rm shape} = D/4H$, for the cylinders.}. Based on the 36 cases of frictional compression simulations, we computed the initial compressive modulus, $E_a$, by fitting a linear function to the stress-strain curve up to 2\% compressive strain and normalized it by the intrinsic Young's modulus of the Neo-Hookean elastomer. For direct comparison, we prescribed Poisson's ratio, $\nu = 0.495$, substituted the same friction coefficients, $\mu$, and cylinder aspect ratios, $H/D$, as in our ROM simulations into Eq. \eqref{eq:analytical_sol_williams}. Figure \ref{fig:apparent_modulus} compares the apparent compressive modulus predicted by the reduced-order model against the analytical solution of \citet{williamsUsingSimpleCompression2008}, given in Eq. \eqref{eq:analytical_sol_williams}. The ROM predictions agree closely with the analytical solution of \citet{williamsUsingSimpleCompression2008} for all the frictional compression cases studied here. For the cylinder with the lowest aspect ratio, $H/D = 0.25$, and the highest friction coefficient, $\mu = 0.3$, the apparent compressive modulus, $E_a$, is more than 1.5 times the intrinsic modulus. For the other cylinder aspect ratios, the maximum discrepancy between the apparent and intrinsic moduli is below 23\% with a monotonic decrease in discrepancy as the aspect ratio, $H/D$, is increased. Friction restricts radial expansion, so cylinders with lower aspect ratios require higher axial stresses to reach the same compressive strain while accommodating the nearly incompressible material response.

\begin{figure}[!ht]
    \centering
    \includegraphics[width=\textwidth]{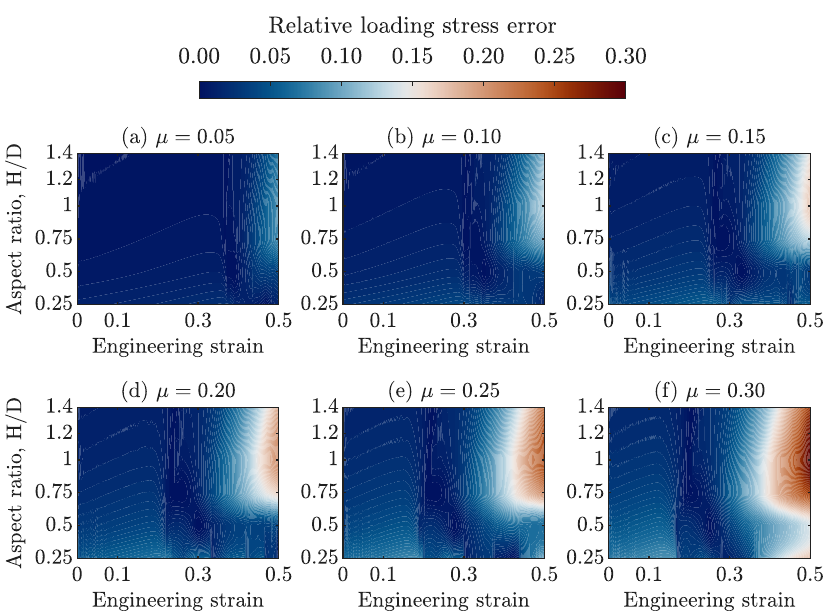}
    \caption{Relative loading stress error between the Abaqus/Explicit FE and ROM predictions, $|\sigma_{\rm FEA} - \sigma_{\rm ROM}|/\sigma_{\rm FEA}$, for different cylinder aspect ratios, $H/D = 0.25, 0.5, 0.75, 1.0, 1.2, \ \text{and}\  1.4$, and friction coefficients, $\mu = 0.05, 0.1, 0.15, 0.2, 0.25, \ \text{and}\ 0.3$, for a Neo-Hookean elastomer up to 50\% uniaxial compression strain.}
    \label{fig:loading_stress_error_contour}
\end{figure}

\begin{figure}[!ht]
    \centering
    \includegraphics[width=\textwidth]{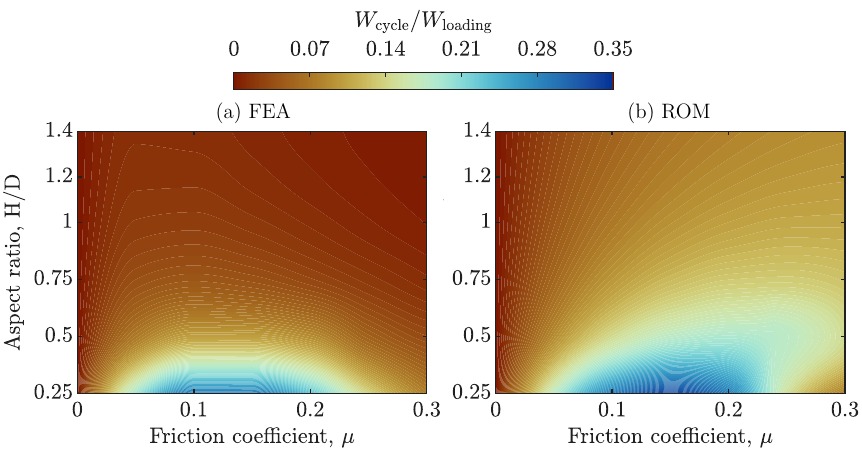}
    \caption{Contour plots showing the ratio of cyclic work to loading work, $\eta = W_{\mathrm{cycle}}/W_{\mathrm{loading}}$, obtained from (a) finite element analyses and (b) the reduced-order model for a Neo-Hookean elastomer ($G = 0.613$ MPa and $K=100 G$) with cylinder aspect ratio ranging from 0.25 to 1.4 and friction coefficient ranging from 0 to 0.3.}
    \label{fig:dissipation_contours}
\end{figure}

Since the reduced-order model was developed based on large deformation kinematics, we now turn our attention to comparing the results against finite element predictions for the entire loading history. Figure \ref{fig:stress_strain_compare} compares engineering stress-strain predictions from the FE and ROM for $\mu = 0.05, 0.15, \ \text{and} \ 0.25$ for all cylinder aspect ratios, and the remaining cases with prescribed friction coefficients, $\mu = 0.1, 0.2, \ \text{and} \ 0.3$ are presented in Figure \ref{fig:additional_stress_strain_compare} in Appendix \ref{sec:appendix-additional-results}. For the cylinder with the lowest aspect ratio, $H/D=0.25$, the FE predictions at 50\% compressive strain exhibit stress amplification factors of 2.97 and 3.40 for friction coefficients of $\mu=0.25$ and $0.3$, respectively, relative to frictionless compression. For cylinders with lower aspect ratios, $H/D=0.25$ and $0.5$, the ROM generally captures the friction-induced stress amplification. For cylinders with higher aspect ratios, $H/D=1.0, 1.2$, and $1.4$, the FE predictions exhibit substantially less sensitivity to the friction coefficient. The ROM agrees closely with FE predictions at small-to-moderate strains, although the strain at the onset of deviation generally decreases with increasing friction coefficient.

\begin{figure}[!ht]
    \centering
    \includegraphics[width=\textwidth]{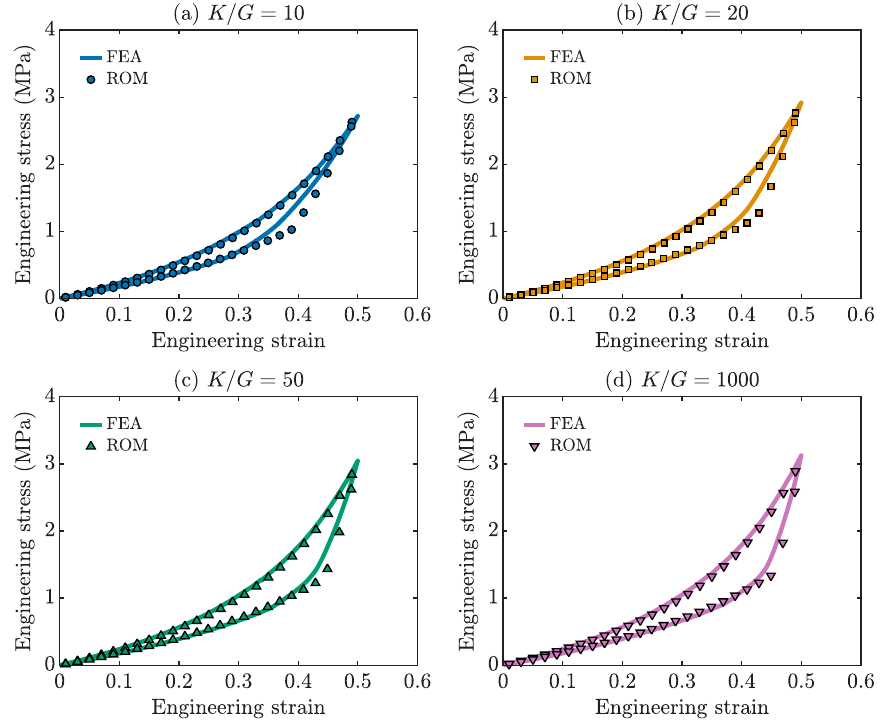}
    \caption{Effect of the bulk-to-shear modulus ratio, $K/G$, on the engineering stress-strain response and friction-induced hysteresis during compression of a cylinder with an aspect ratio, $H/D = 0.25$, friction coefficient, $\mu = 0.1$, and shear modulus, $G = 0.613$ MPa.}
    \label{fig:compressibility_study}
\end{figure}

To further quantify the difference, we plotted the relative error between the FE and ROM predictions of engineering stress during loading for all frictional compression cases in Figure \ref{fig:loading_stress_error_contour}. The loading stress error contours generally show increasing relative error with increasing friction coefficient. At 50\% compressive strain and the highest friction coefficient, $\mu=0.3$, the relative loading stress error ranges from 25.6\% to 29.6\% for cylinders with $H/D\geq0.75$. For the cylinder with the lowest aspect ratio, $H/D=0.25$, the error remains within 10\% throughout the evaluated loading range for friction coefficients up to $\mu=0.2$. At $\mu=0.3$, the cylinder with $H/D=0.5$ exhibits the lowest relative error of approximately 14.3\% at maximum compression.

We quantified the hysteresis using the net work over a complete loading–unloading cycle, $W_{\mathrm{cycle}}=\oint F_{\mathrm c} \ du_{\mathrm c}$, where $u_{\mathrm c}$ denotes the platen displacement measured positive in compression. The loading work, $W_{\mathrm{loading}}=\int_{\mathrm{loading}}F_{\mathrm c} \ du_{\mathrm c}$, is the work supplied during compression alone. We report the fraction $\eta = W_{\mathrm{cycle}}/W_{\mathrm{loading}}$, using the loading work of the corresponding model. The numerator includes the negative work during unloading and therefore represents the area enclosed by the force-displacement loop. Figure \ref{fig:dissipation_contours} shows the FE and ROM predictions of the ratio of dissipated work to loading work, $\eta$, for all the cylinder aspect ratios and friction coefficients studied in this work. The FE predictions generally exhibit larger normalized cycle work for cylinders with lower aspect ratios. Although the ROM captures the pronounced hysteresis observed for the lowest aspect ratio, it increasingly overpredicts the normalized cycle work for other geometries, particularly at higher friction coefficients. Figures \ref{fig:stress_strain_compare} and \ref{fig:additional_stress_strain_compare} also show that cylinders with lower aspect ratios exhibit higher dissipation than the cylinders with higher aspect ratios. Both FE and ROM predict the maximum ratio of dissipated work to loading work at $H/D=0.25$, but at different friction coefficients: $\mu=0.10$ for FE\footnote{The ratio at $\mu=0.15$ is nearly identical: 29.03\%, compared with 29.10\% at $\mu=0.10$.} and $\mu=0.15$ for ROM. This behavior can be explained with the aid of Eqs. \eqref{eq:slip-eq}--\eqref{eq:fric-diss}; at moderate friction coefficients when the normalized cycle work is maximum, both the extent of sliding and resistive tractions are high enough to maximize the fraction of loading work dissipated per cycle.

The preceding FE and ROM simulations used a bulk-to-shear modulus ratio, $K/G = 100$, to enforce nearly-incompressible behavior of the elastomer. To assess the effect of compressibility, we repeated the simulations by varying $K/G = 10, 20, 50, \ \text{and} \ 1000$. For this study, we chose the cylinder with an aspect ratio, $H/D = 0.25$, and a friction coefficient, $\mu = 0.1$. This geometry exhibited strong friction-induced stress amplification, and this combination of parameters produced the maximum ratio of dissipated work to loading work in the FE simulations shown in Figure \ref{fig:dissipation_contours}(a). Figure \ref{fig:compressibility_study} illustrates the compressive stress-strain response, as well as the comparison between FE and ROM predictions, for different bulk-to-shear modulus ratios, $K/G$. The overall agreement between the FE and ROM stress–strain predictions improves slightly with increasing $K/G$, although the discrepancies in peak stress and cycle work vary non-monotonically. Increasing $K/G$ from 100 to 1000 raises the FE peak stress by 1.26\% and the dissipated work by 5.5\%, and the ROM captures both trends.

\begin{figure}[!htbp]
    \centering
    \includegraphics[width=0.6\textwidth]{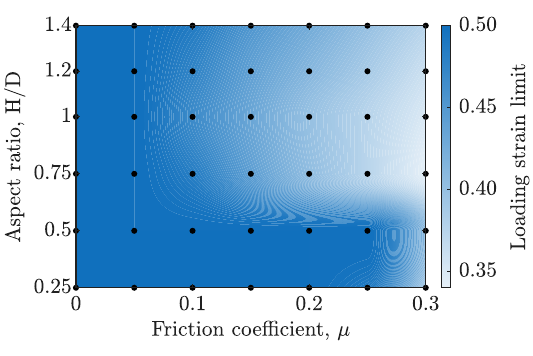}
    \caption{Loading strain applicability envelope of the reduced-order model for a Neo-Hookean elastomer with $G=0.613$ MPa and $K/G=100$. Color indicates the last loading strain before the relative stress error, $|\sigma_{\rm ROM}-\sigma_{\rm FE}|/|\sigma_{\rm FE}|$, first exceeds 10\%, evaluated from 5\% compressive strain onward. A limit of 50\% indicates that the criterion is satisfied through the maximum strain tested. Black dots represent the simulated combinations of cylinder aspect ratio, $H/D$, and friction coefficient, $\mu$.}
    \label{fig:application_envelope}
\end{figure}

Figure \ref{fig:application_envelope} summarizes the applicability of the proposed ROM in terms of loading stress accuracy across the cylinder aspect ratios and friction coefficients studied. For each combination, the limiting strain is the last strain before the relative difference between ROM and FE predictions first exceeds 10\%, evaluated from 5\% compression onward. A limit of 50\% therefore indicates agreement within this tolerance throughout the evaluated loading range. Increasing friction generally reduces the applicable strain range, with the extent of this reduction depending on cylinder aspect ratio. The envelope provides a practical guide for selecting specimen geometry, friction conditions, and calibration strain range for the Neo-Hookean benchmark with $K/G=100$. It does not establish the same level of accuracy for unloading or dissipated work.

\section{Application to inverse characterization of nitrile butadiene rubber}
\label{sec:inverse-characterization-example}

One application of the proposed model is the fast inverse characterization of elastomers from large frictional compression experiments. We used stress relaxation data for nitrile butadiene rubber (Buna-N) from \citet{sukcharoenExperimentalNumericalEvaluations2022} to identify the parameters of the Yeoh hyperelastic \citep{yeohHyperelasticMaterialModels1997} and Bergstr\"om-Boyce viscoelastic models \citep{bergstromConstitutiveModelingLarge1998}, and subsequently validated the calibrated parameters by performing FE simulations.

\subsection{Parameter identification using reduced-order model}
\label{sec:sukcharoen-calibration}

Nitrile butadiene rubber, also known as Buna-N, is known to exhibit viscoelastic response under mechanical loading. To investigate the time-dependent characteristics of Buna-N, \citet{sukcharoenExperimentalNumericalEvaluations2022} performed stress relaxation tests on cylindrical specimens, 8 mm in height and 12.7 mm in diameter, cut from manufacturer-supplied rubber sheets using a cutting die. The authors measured the coefficient of friction, $\mu = 0.24$, between the specimen and compression platens using a tribometer. Following ASTM D6147, the specimens were compressed to prescribed engineering strains between 10\% and 50\% over 30 s and then held at those strains for 2 hours. The authors reported compressive stress–strain curves during loading and stress relaxation curves during the hold period. Considering the cylinder aspect ratio, $H/D \approx 0.63$, and the friction coefficient, $\mu = 0.24$, we decided to limit our parameter identification procedure to 40\% strain\footnote{This choice was made based on Figure \ref{fig:application_envelope} while acknowledging the constitutive behaviors of Sylgard 184 and Buna-N are not identical. Additionally, we are using $K_{\eq}/G_{\eq} = 50$ for Buna-N.}.

\begin{figure}[!ht]
    \centering
    \includegraphics[width=\textwidth]{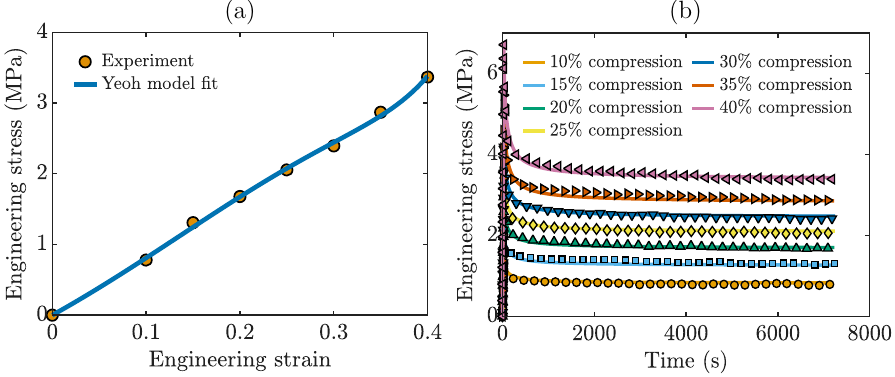}
    \caption{Material parameter identification for nitrile butadiene rubber (Buna-N) from compressive stress relaxation tests: (a) equilibrium Yeoh hyperelastic model fit to the terminal compressive stress up to 40\% engineering strain and (b) Bergstr\"om-Boyce model fit to the stress relaxation at applied engineering strains from 10\% to 40\%. The solid lines represent the model fits and symbols represent the experimental data from \citet{sukcharoenExperimentalNumericalEvaluations2022} in both (a) and (b).}
    \label{fig:sukcharoen_calibration}
\end{figure}

Since the specimens reached a near-equilibrium state at the end of relaxation tests, we constructed the equilibrium stress-strain pairs from the terminal engineering stress and corresponding applied strain. For the equilibrium part of the strain energy, we assumed the following form of the compressible Yeoh hyperelastic potential \citep{yeohHyperelasticMaterialModels1997}:
\begin{equation}    \label{eq:yeoh-model}
    \Psi_{\eq}(\bar{I}_1, J) = C_{10} (\bar{I}_1 - 3) + C_{20} (\bar{I}_1 - 3)^2 + C_{30} (\bar{I}_1 - 3)^3 + \frac{K_{\eq}}{2} (J-1)^2.
\end{equation}
where $\bar{I}_1 = \tr (\barVect{C})$ is the first isochoric invariant of the deformation, $C_{10}$, $C_{20}$, and $C_{30}$ are the material parameters characterizing the deviatoric part and $K_{\eq}$ is the bulk modulus representing the volumetric part. Since no volumetric deformation measurement was available, we assumed an equilibrium bulk-to-shear modulus ratio, $K_{\eq}/G_{\eq} = 50$, to enforce quasi-incompressibility of the material, where $G_{\eq} = 2 C_{10}$ is the equilibrium shear modulus at small strain. At each Gauss quadrature point, the first Piola-Kirchhoff stress was obtained by the pull-back operation on the Cauchy stress, $\vsigma = \vsigma_{\eq}$, evaluated using Eq. \eqref{eq:yeoh-model}. Then the engineering stress was obtained by normalizing the contact force \eqref{eq:discretized-platen-force} by the undeformed cross-sectional area. Given the objective function is to minimize the error between the predicted and experimental stress-strain data, we utilized the nonlinear least-squares solver, \texttt{lsqnonlin}, from MATLAB to perform the parameter optimization. Figure \ref{fig:sukcharoen_calibration}(a) shows the Yeoh model fit to the equilibrium stress-strain data, and Table \ref{tab:yeoh_bb_parameters} lists the fitted Yeoh model parameters, $C_{10}$, $C_{20}$, and $C_{30}$.

\begin{table}[!ht]
    \centering
    \begin{tabular}{cc}
        \toprule \toprule
        \textbf{Material parameters} & \textbf{Values}          \\
        \toprule \toprule
        $C_{10}$ (Pa)                   & \num{1.1154e6}        \\
        $C_{20}$ (Pa)                   & \num{-6.2333e5}       \\
        $C_{30}$ (Pa)                   & \num{2.4791e5}        \\
        \midrule
        Shear modulus, $G_{\neql}$ (Pa) & \num{1.7018e6}        \\
        Stretch prefactor, $C_1$        & \num{1.2902e-16}      \\
        Stretch exponent, $C_2$         & \num{-0.30834}        \\
        Stress exponent, $m$            & \num{2.1938}          \\
        \bottomrule
    \end{tabular}
    \caption{Fitted Yeoh hyperelastic and Bergstr\"om-Boyce viscoelastic parameters using compression data from 10\% to 40\% strain. The stretch prefactor, $C_1$, has units of $\mathrm{Pa}^{-m} \ \mathrm{s}^{-1}$, whereas the stretch exponent, $C_2$, and stress exponent, $m$, are dimensionless.}
    \label{tab:yeoh_bb_parameters}
\end{table}

To capture the viscoelastic response, we assumed a single non-equilibrium process with its elastic part represented by the following Neo-Hookean potential:
\begin{equation}    \label{eq:neq-neo-hookean-model}
    \Psi_{\neql}(\bar{I}_1^e, J^e) = \frac{G_{\neql}}{2} (\bar{I}_1^e - 3) + \frac{K_{\neql}}{2} (J^e - 1)^2,
\end{equation}
where $\bar{I}_1^e = \tr (\barVect{C}^e)$ is the first isochoric invariant of the non-equilibrium elastic deformation, and $G_{\neql}$ and $K_{\neql}$ are the non-equilibrium shear and bulk moduli, respectively. Since the viscous flow is isochoric, both volumetric energy contributions remain active during relaxation, resulting in a combined bulk modulus of $ K = K_{\mathrm{eq}} + K_{\mathrm{neq}}$. To represent the stress-driven viscous flow, we adopted the following constitutive relations for the viscous stretch rate from \citet{bergstromConstitutiveModelingLarge1998}:
\begin{equation}    \label{eq:bergstrom-boyce-model}
    \dot{\gamma}^{v} = C_1 \left( \bar{\lambda}^v - 1 + \delta \right)^{C_2} \lVert \widetilde{\vtau}_{\neql} \rVert^m,
\end{equation}
where $C_1$ is the stretch prefactor, $C_2$ is the stretch exponent, $m$ is the stress exponent, $\delta$ is the strain regularization constant, $\bar{\lambda}^{v} = \sqrt{\tr (\barVect{C}^v)/3}$ is the viscous stretch, and $\barVect{C}^v = {\barVect{F}^v}^{\T} \barVect{F}^v$ is the right isochoric viscous Cauchy-Green tensor. In this work, we assumed $\delta = 10^{-3}$. For the viscoelastic model, we evaluated the Cauchy stress as the sum of the equilibrium Yeoh and non-equilibrium Neo-Hookean contributions, $\vsigma = \vsigma_{\eq} + \vsigma_{\neql}$. As described earlier, we then performed a pull-back operation on the Cauchy stress, $\vsigma$, to obtain the first Piola-Kirchhoff stress, $\vect{P}$, to solve the boundary value problem. For viscoelastic parameter identification, we used 7 pairs of compression ramp and stress relaxation experimental data from 10\% to 40\% strain \citep{sukcharoenExperimentalNumericalEvaluations2022}. We held the already-fitted Yeoh hyperelastic model parameters fixed, and calibrated $G_{\neql}$, $C_1$, $C_2$, and $m$ with $K_{\neql} = 50 G_{\neql}$ imposed as a constraint, by minimizing the error between the ROM predictions and experimental data through the same nonlinear least-squares solver, \texttt{lsqnonlin}, from MATLAB as before. To balance the contributions of the individual datasets, the stress residuals for each ramp and relaxation curve were normalized by the maximum absolute measured stress of that curve and weighted by the inverse square root of the number of observations. The Bergstr\"om–Boyce fit required 45 residual evaluations over eight optimization iterations, including the evaluations used to approximate the Jacobian. Each residual evaluation involved seven ramp-only and seven ramp–hold simulations, for a total of 630 forward simulations during viscoelastic optimization. A complete ramp–hold simulation with the fitted parameters took 24.82–29.39 s in the ROM, with a mean of 27.16 s and a median of 26.80 s. Figure \ref{fig:sukcharoen_calibration}(b) shows the viscoelastic model fit to the compression ramp and stress relaxation data with calibrated parameters listed in Table \ref{tab:yeoh_bb_parameters}.

\subsection{Validation of the calibrated parameters through finite element analyses}
\label{sec:sukcharoen-validation}

\begin{figure}[!ht]
    \centering
    \includegraphics[width=0.75\textwidth]{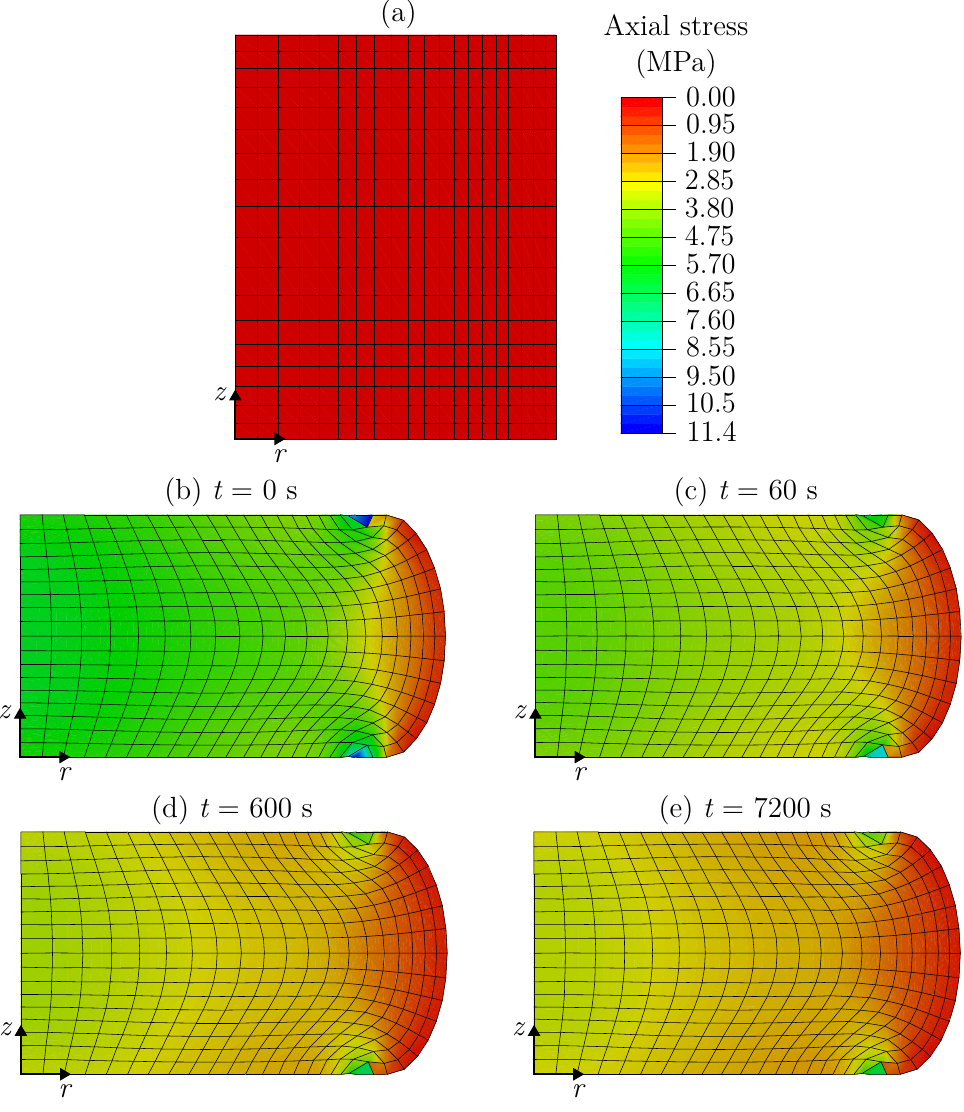}
    \caption{(a) Undeformed finite element mesh used in the present analysis of the Buna-N cylinder in stress relaxation studies by \citet{sukcharoenExperimentalNumericalEvaluations2022} and (b)--(e) contours of the Cauchy stress, $\sigma_{zz}$, at selected times during stress relaxation after compression to 40\% strain.}
    \label{fig:Sukcharoen_mesh_stress_contour}
\end{figure}

Material parameters obtained for Buna-N using our reduced-order model relied on simplified kinematic assumptions, a prescribed pressure distribution, and a global stick-slip based contact model. Additionally, the maximum strain was chosen empirically based on an applicability envelope developed for a Neo-Hookean elastomer. Since all seven experimental strain levels were included in the calibration, we performed finite element simulations of the same relaxation tests in Abaqus/Explicit to assess the transferability of the ROM-identified material parameters to a finite element model of the same experiments. An axisymmetric cylinder of height, $H = 8$ mm, and diameter, $D = 12.7$ mm, was placed between two analytical rigid platens as shown in Figure \ref{fig:Sukcharoen_mesh_stress_contour}(a). The cylinder was discretized using 360 CAX4R elements using a biased mesh approach with the smallest elements towards the top and bottom edges. The smallest and largest elements were $0.2220 \times 0.3175$ mm and $0.4355 \times 0.5970$ mm, respectively. For the material model, we used the same constitutive description as used in the calibration procedure, given in Eqs. \eqref{eq:yeoh-model}--\eqref{eq:bergstrom-boyce-model}. We implemented the material model as a user material subroutine (VUMAT), and prescribed the calibrated material parameters listed in Table \ref{tab:yeoh_bb_parameters}. For boundary conditions, we prescribed $u_r(0,Z) = 0$ along the axis of symmetry throughout the simulations. Similar to the preceding example, we constrained the axial displacement of the bottom-center node of the cylinder to avoid rigid body motion. We chose the Coulomb friction law (Eq. \eqref{eq:coulomb-law}) with a friction coefficient, $\mu = 0.24$, between the platens and the top and bottom edges of the cylinder. We then prescribed a downward velocity to the top platen for 30 s to apply the prescribed strain and held it there for 2 hours. The bottom platen remained fixed throughout the simulations. Fixed mass-scaling factors of $10^4$ and $10^6$ were prescribed during the loading and hold steps, respectively, to reduce the computational cost while retaining the experimental loading and hold durations. Across all seven simulations, the recorded kinetic and artificial strain energies remained below 0.008\% and 1.03\% of the internal energy, respectively, supporting the quasi-static interpretation of the results. Similar to the calibration, we performed 7 simulations by varying the applied compressive strain from 10\% to 40\% at an interval of 5\% strain. For the same seven ramp–hold cases, Abaqus/Explicit took 2.28–5.02 hrs per case, with a mean of 3.53 hrs and a median of 2.59 hrs\footnote{The reported runtimes reflect the hardware and simulation settings used in this study. The Abaqus/Explicit timings depend in particular on the stable time increments associated with the chosen meshes and mass scaling.}.

\begin{figure}[!htbp]
    \centering
    \includegraphics[width=0.5\textwidth]{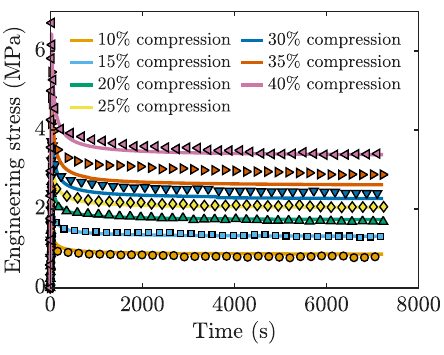}
    \caption{Comparison of FE-predicted stress relaxation (solid lines) with experimental data (symbols) from \citet{sukcharoenExperimentalNumericalEvaluations2022} for applied strains from 10\% to 40\%.  The simulations used Yeoh hyperelastic and Bergstr\"om–Boyce viscoelastic parameters identified with the reduced-order model.}
    \label{fig:sukcharoen_validation}
\end{figure}

Figure \ref{fig:Sukcharoen_mesh_stress_contour}(b)--(e) shows the Cauchy stress, $\sigma_{zz}$, contours at different stages during the stress relaxation at 40\% compressive strain. At the beginning of the stress relaxation, the cylinder develops a barreled profile with an inhomogeneous axial stress distribution. Approximately 90\% of the stress drop occurs within the first 600 s, and by 2 hours, the cylinder approaches equilibrium. Figure \ref{fig:sukcharoen_validation} shows the stress relaxation plots for all 7 cases against the experimental results from \citet{sukcharoenExperimentalNumericalEvaluations2022}. Up to 30\% compression, the FE predictions agree reasonably with the experimental data. The largest relative root-mean-square error of 10.77\% occurs at 35\% compression, calculated by dividing the time-weighted RMS stress difference by the RMS experimental stress over the hold period. During relaxation, the mean FE stress was 0.252 MPa below the ROM prediction at 35\% compression, compared with 0.066 MPa at 40\%. In the 40\% compression FE simulation, rollover brought a second ring of sidewall nodes into sustained contact with each platen at approximately 37\% strain. The resulting increase in end restraint, which the ROM cannot represent, may partly explain the closer agreement at 40\%.

\section{Conclusions}
\label{sec:conclusions}

In this work, we presented a reduced-order model, posed as a finite deformation boundary value problem, for frictional compression of elastomers with hyperelastic and viscoelastic constitutive laws. Through numerical benchmarking against a Neo-Hookean elastomer, we studied how cylinder geometry and friction coefficient change the apparent stress-strain response and dissipation behavior. Friction amplified the apparent compressive modulus and peak stress most strongly in cylinders with lower aspect ratios. The fraction of loading work dissipated per cycle peaked at intermediate friction coefficients. Across the 42 Neo-Hookean benchmark cases, the ROM predicted loading stress within 10\% of the FE results from 5\% compression up to limiting strains of 34.2\% to 50\%, depending on aspect ratio and friction coefficient. Relying on this, we also demonstrated how the proposed model can be used to identify hyperelastic and viscoelastic material parameters from large frictional compression experiments up to 40\% strain within a practically acceptable range of error. For the numerical examples presented in this work, the median Abaqus/Explicit forward simulation took approximately 675 times as long as the ROM for hyperelastic Sylgard 184 and 347 times as long for viscoelastic Buna-N, illustrating the computational benefit of the ROM for repeated forward solves during parameter identification. However, the current work is not without limitations. Reduced kinematic description of barreling is unable to represent any change in contact topology and our prescribed contact pressure distribution is an empirical constitutive choice. Additionally, a consequence of the global contact stretch assumption is that our current numerical solution procedure cannot accommodate simultaneous stick and slip subregions at the contact interface. It is perhaps possible to introduce contact pressure as an unknown field variable to the system of governing equations through Hu–Washizu type mixed variational principle and develop an advanced numerical solution technique where stick and slip subregions can be treated simultaneously at the contact interfaces. Our future work will address these issues to improve the accuracy of the model and enhance the range of the validity envelope. Nevertheless, we expect this work to lead the way forward to develop improved reduced-order theories and numerical solution techniques in future to overcome the limitations of the present work.


\section*{CRediT author statement}

\textbf{Bibekananda Datta:} Conceptualization, Methodology, Software, Validation, Formal analysis, Data Curation, Visualization, Writing -- Original Draft.
\textbf{Sushan Nakarmi:} Conceptualization, Investigation, Validation, Project administration, Resources, Funding acquisition, Writing -- Review \& Editing.
\textbf{Jeffery A. Leiding:} Project administration, Funding acquisition, Writing -- Review \& Editing.
\textbf{Nitin P. Daphalapurkar:} Conceptualization, Methodology, Investigation, Project administration, Resources, Funding acquisition, Writing -- Review \& Editing.

\section*{Declaration of competing interest}

The authors declare that they have no known competing financial interests or personal relationships that could have appeared to influence the work reported in this article.

\section*{Acknowledgment}

The work presented in this manuscript was performed under the auspices of the Dynamic Materials Properties program at Los Alamos National Laboratory, operated by Triad National Security, LLC (Contract No. 89233218CNA000001), for the National Nuclear Security Administration agency of the U.S. Department of Energy.

\section*{Data availability statement}

No new experimental data were generated to perform the work described in this manuscript. The details of the numerical simulations can be made available upon request to the authors.

\section*{Declaration of generative SI and SI-assisted technologies in the manuscript}

During the preparation of this work, B.D. used Codex from OpenAI to assist with the development of pre- and post-processing scripts and language editing. B.D. reviewed and revised the output as necessary, and the authors take full responsibility for the article.

\begin{appendices}

\renewcommand{\thetable}{\Alph{section}\arabic{table}}
\numberwithin{figure}{section}
\numberwithin{equation}{section}
\counterwithin{remark}{section}

\section{Additional results from parametric studies}
\label{sec:appendix-additional-results}
\setcounter{figure}{0}

\begin{figure}[!ht]
    \centering
    \includegraphics[width=0.5\textwidth]{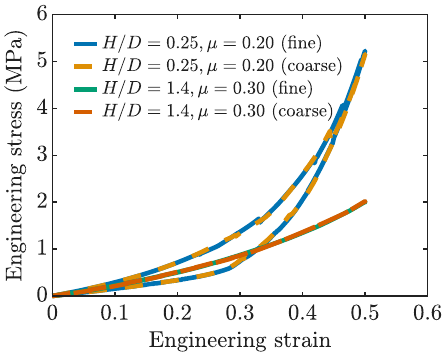}
    \caption{Abaqus/Explicit mesh sensitivity study of two representative frictional compression cases from parametric studies with fine (1440 elements) and coarse (360 elements) meshes.}
    \label{fig:mesh_convergence_study}
\end{figure}

Figure \ref{fig:mesh_convergence_study} compares the stress--strain responses obtained with two mesh resolutions for two representative cases from the parametric study, (a) $H/D=0.25$ and $\mu=0.2$ and (b) $H/D=1.4$ and $\mu=0.3$. The fine mesh contains 1440 elements, as described in Section \ref{sec:numerical-benchmarking}, and the coarse mesh contains 360 elements, with half as many elements in each of the radial and axial directions. For both cases, the stress-strain responses are nearly identical for coarse and fine mesh. We used the fine (1440 elements) mesh throughout the parametric study to provide finer spatial resolution near the platen edges, where lateral surface rollover initiates.

\begin{figure}[!htb]
    \centering
    \includegraphics[width=0.5\textwidth]{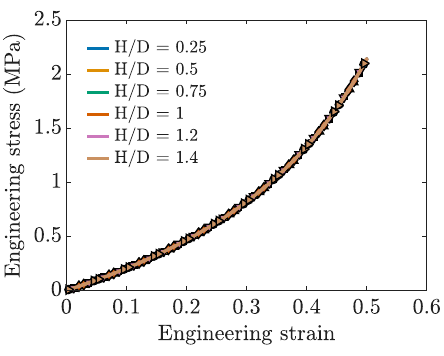}
    \caption{Comparison of engineering stress–strain responses predicted by Abaqus/Explicit (solid lines) and the reduced-order model (symbols) for cylinders with different aspect ratios under frictionless compression ($\mu=0$) to 50\% engineering strain.}
    \label{fig:frictionless_comparison}
\end{figure}

\begin{figure}[H]
    \centering
    \includegraphics[width=\textwidth]{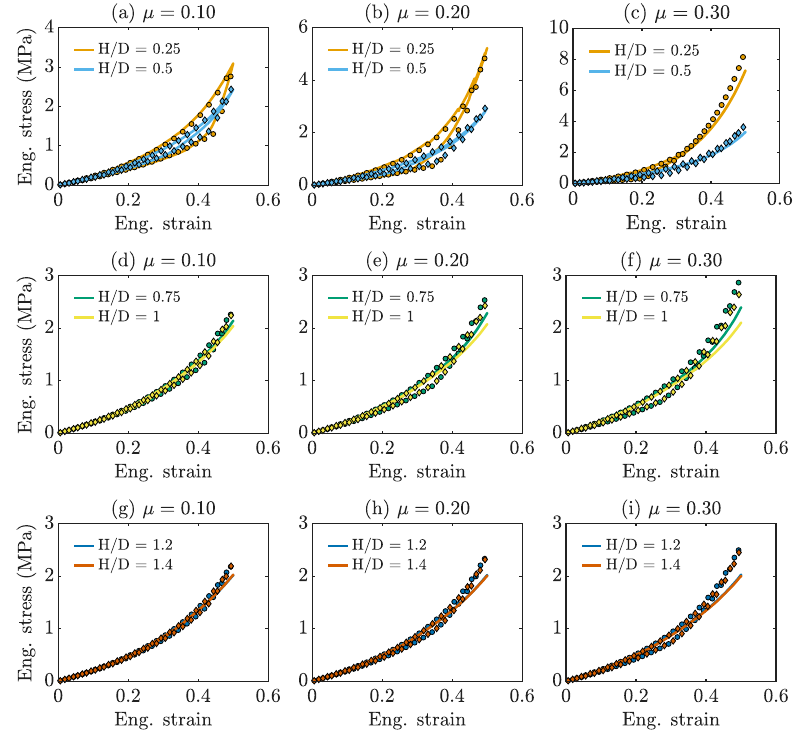}
    \caption{Comparison of the engineering stress–strain responses predicted by Abaqus/Explicit finite element analyses (solid lines) and the reduced-order model (symbols) for cylinders with aspect ratios, $H/D = 0.25, 0.5, 0.75, 1.0, 1.2, \ \text{and}\  1.4$, and friction coefficients, $\mu = 0.1, 0.2, \ \text{and}\ 0.3$, for a Neo-Hookean elastomer with $G = 0.613$ MPa and $K = 100G$ up to 50\% uniaxial compression strain.}
    \label{fig:additional_stress_strain_compare}
\end{figure}

Figure \ref{fig:frictionless_comparison} shows the FE and ROM stress-strain response of a Neo-Hookean elastomer with a shear modulus of $G = 0.613$ MPa and bulk-to-shear modulus ratio of $K/G = 100$ for ideal frictionless compression between two rigid platens. For the reported aspect ratios, the stress–strain responses are identical, as expected, with no frictional dissipation. Figure \ref{fig:additional_stress_strain_compare} shows the comparison between FE and ROM predictions from the parametric studies discussed in Section \ref{sec:numerical-benchmarking} for all the aspect ratios and friction coefficients, $\mu = 0.1, 0.2, \ \text{and} \ 0.3$.

\end{appendices}

\bibliographystyle{elsarticle-harv}         
\bibliography{Contact-Model.bib}            

\end{document}